\documentclass{article}
\PassOptionsToPackage{numbers,compress}{natbib}
\usepackage[preprint,main]{neurips_2026}
\usepackage[utf8]{inputenc}
\usepackage[T1]{fontenc}
\usepackage{amsmath,amssymb,amsthm,mathtools}
\usepackage{graphicx,booktabs,array,multirow}
\usepackage{microtype,xcolor,url}
\usepackage{needspace,placeins}
\usepackage{hyperref}
\hypersetup{colorlinks=true,linkcolor=blue!45!black,citecolor=blue!45!black,urlcolor=blue!45!black,
 pdftitle={Boundary-to-Grid Multiscale Operator Learning for Varying Domains and Boundary Conditions},
 pdfauthor={Xinliang Liu}}

\newcommand{\eps}{\varepsilon}

\newcommand{\method}{BGMO}
\newcolumntype{P}[1]{>{\raggedright\arraybackslash}p{#1}}
\title{Boundary-to-Grid Multiscale Operator Learning for Varying Domains and Boundary Conditions}
\author{Xinliang Liu \\
Shenzhen Loop Area Institute \\
\texttt{xinliangliu@slai.edu.cn}}
\begin{document}
\maketitle
\begin{abstract}
Learning solution operators on varying domains requires reconciling irregular boundary observations with the regular grids used for efficient computation. Curved walls and holes carry spatially varying boundary data whose influence extends throughout the domain, yet a grid representation must convey where and how those data are prescribed. We introduce the Boundary-to-Grid Multiscale Operator (BGMO), which learns features from boundary positions, normals and values and deposits them onto each computational grid using fixed, arc-length-weighted local stencils. A multilevel convolutional network combines these boundary fields with the interior source and occupancy, learns their nonlocal response, and predicts the solution at requested points. In experiments on synthetic two-dimensional Dirichlet Poisson problems, BGMO achieves lower mean solution error than the specified boundary-to-grid Fourier neural operator (BG-FNO) and geometry-informed neural operator adaptation under common training and model selection, on both unseen domains from the training families and new geometric compositions. The results demonstrate an explicit interface between irregular boundary data and multiscale Cartesian computation, supporting solution prediction across the tested variations in geometry and boundary values.
\end{abstract}
\section{Introduction}
\label{sec:intro}
Learning a solution operator on changing domains requires more than identifying which grid points lie inside a domain. The model must represent where boundary data are prescribed and how those data influence the interior. A hole introduces another boundary carrying its own values; a curved wall changes both position and orientation. A useful representation must connect these irregular observations to the computation that predicts the solution.

Cartesian networks offer efficient structured computation, but an irregular domain must first be described on regular arrays. This creates a distinction between \emph{encoding the boundary} and \emph{learning its response}. Depositing a boundary value near a wall records its location; it does not determine the value's influence at a distant point. For an elliptic equation, that response depends on the whole boundary and the volume source. The representation and the response model must therefore be considered together.

We introduce the \emph{Boundary-to-Grid Multiscale Operator}, abbreviated \method{}. A marker encoder combines boundary position, orientation and prescribed value into multichannel features. Fixed, arc-length-weighted stencils transfer these features directly to each computational grid. A multilevel convolutional network combines the boundary fields with occupancy and the volume source, propagates their influence through the domain, and predicts the solution at requested points. This construction supplies spatial boundary inputs at every grid scale.

We compare BGMO with a boundary-to-grid Fourier neural operator (BG-FNO) under matched training and model selection. Both use the same encoder architecture and input/output interfaces, with separately fitted weights. BGMO has lower mean error on unseen domains from the training families and on new geometric compositions, at both evaluation resolutions. Its smaller parameter count does not give faster prepared inference. After training only at $N=32$, mean error increases at the finer $N=64$ observation/query resolution not seen during training, without fine-tuning. These observations concern the complete trained predictors; the experiment does not identify which component accounts for their difference. A frozen geometry-informed neural operator (GINO) adaptation is additionally evaluated on the same, previously opened confirmation cohort under common training and selection settings. This supplement supports the same-cohort three-model comparison, while transport-control results on another cohort remain contextual.

\section{Related work}
Neural operators learn maps between input and solution fields \citep{kovachki2023neural,li2021fno,lu2021deeponet}. For varying domains, the choice of representation becomes part of that map. A Fourier neural operator with learned domain deformations changes the computational geometry, while a geometry-informed neural operator transfers irregular observations to and from an internal Cartesian grid \citep{li2023geofno,li2023gino}. Other structured-grid approaches encode geometry through smoothed characteristic functions inside Fourier integral layers \citep{liu2023dafno}, or partition nonuniform observations into subdomains represented on local uniform grids \citep{liu2023nuno}. Optimal transport provides another way to map irregular samples to a computational domain and decode predictions back to physical space \citep{li2025otno}.

Convolutional neural operators and representation-equivalent neural operators address consistency between continuous fields and their discrete representations \citep{raonic2023cno,bartolucci2023reno}. Multilevel processing also has established precedents, including multigrid neural operators \citep{he2024mgno}. To address spectral bias in multiscale operator learning, \citet{liu2024spectral} combine hierarchical attention with an empirical $H^1$ loss to improve the learning of high-frequency components.

The multiple-input operator network (MIONet) encodes input functions in separate branch networks and combines them with an output-coordinate trunk through a tensor-product construction \citep{jin2022mionet}. Its extension to metric-space inputs includes varying domains and demonstrates solution prediction for Poisson problems with changing geometry and source terms \citep{xiao2024varyingmionet}. General operator transformers use heterogeneous attention to combine multiple input functions on irregular meshes, with geometric gating for multiscale structure \citep{hao2023gnot}. These works establish multiple-input operator learning as a precedent for treating geometry and physical data together.

A deformation-based framework relates functions on changing domains through domain mappings and derives convergence results under explicit assumptions \citep{xiao2026deformation}. The manifold function encoder uses integrals against basis functions to encode both a manifold and the function defined on it, including joint interior and boundary inputs \citep{hu2025manifold}.

Boundary-dependent inputs are equally important precedents. Boundary-embedded neural operators supply learned global boundary context to graph updates; learned function extensions turn boundary data into features over the domain \citep{wang2024beno,mousavi2026extensions}. Geometry-aware attention offers another route \citep{wen2025gaot}.

Our construction belongs to this broader boundary-to-domain design space. It uses fixed, sparse transfer to place learned marker features on each physical grid scale, followed by multilevel convolutional propagation. It borrows the transfer structure of immersed-boundary methods \citep{peskin2002ib}; feature deposition itself is not a classical immersed-boundary solve or an exact boundary constraint. The kernel, weighted normalization and convolutional blocks are established ingredients; the proposed construction couples their spatial boundary inputs to the multilevel response.

\section{Boundary-to-Grid Multiscale Operator}
\label{sec:interfaces}
BGMO consists of a marker encoder, a fixed boundary-to-grid transfer and a multilevel convolutional network. The encoder and transfer represent irregular boundary observations as Cartesian feature fields. The network combines these fields with the interior source and occupancy to predict the solution. The transfer locates boundary information on the grids; the convolutions learn how its influence extends through the domain.

\subsection{Problem and observations}
We consider the solution map $(\Omega,f,g)\mapsto u$ for the Dirichlet Poisson partial differential equation (PDE),
\begin{equation}
\Delta u=f\quad\text{in }\Omega\subset[0,1]^2,
\qquad u=g\quad\text{on }\partial\Omega.
\label{eq:pde}
\end{equation}
The inputs are source samples at active Cartesian cell centers and boundary markers $(X_j,n_j,\ell_j,g_j)$. Here $X_j$ is a boundary position, $n_j$ the outward domain normal, $\ell_j>0$ the arc length represented by that marker, and $g_j$ its prescribed value. The occupancy mask $\chi$ records which observation centers lie inside the domain. Boundary markers retain subcell positions that this sampled mask alone does not describe. All boundary values used by the discrete reference are supplied; matrix rows, stencil distances and solution labels are not prediction inputs.

We distinguish the observation resolution $N_{\mathrm{obs}}$, the computational grids, and the output query set $\mathcal Y=\{y_r\}$. Computational levels run from the finest level $l=0$ to the coarsest level $l=L$. Level $l$ has centers $x_i^{(l)}$ and spacing $H_l$; these grids may be held fixed while observations or output locations change. On Cartesian output grids, $N_{\mathrm{out}}$ specifies query density. These three choices describe different parts of the predictor.

\subsection{Boundary feature encoding and transfer}
\begin{figure}[t]
\centering
\includegraphics[width=\linewidth]{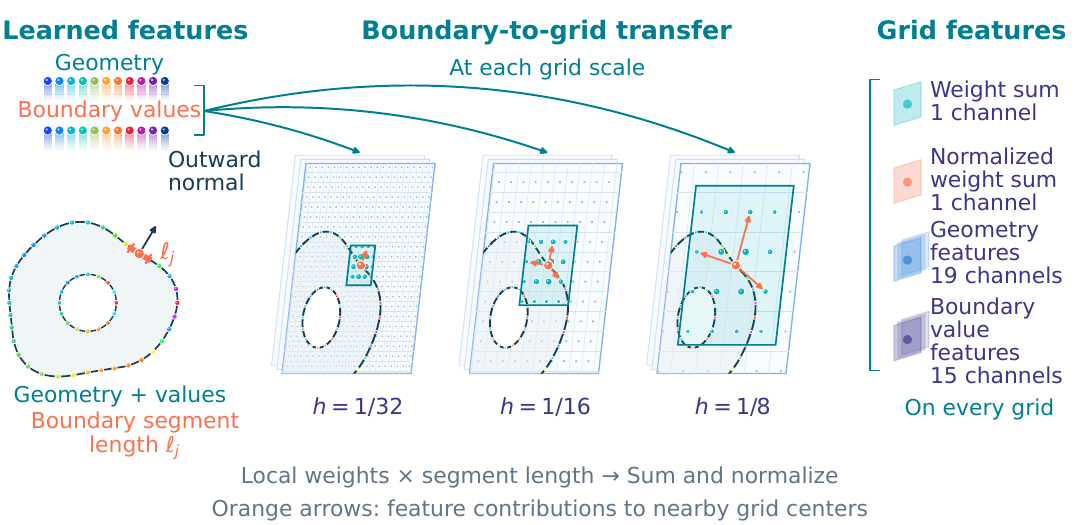}
\caption{Boundary-to-grid encoding, expanding the marker-feature and transfer stage of Figure~\ref{fig:interfaces}. Geometry and boundary values form the feature groups $G_j$ and $D_j$ in Equation~\eqref{eq:tokens}. The circular-cap bars identify these two streams; their colors and number are schematic, not channel counts or activations. The orange arc with end ticks marks the represented boundary length $\ell_j$, and the dark arrow is the outward domain normal. Long teal arrows send the same original marker features independently to each computational scale. Short orange arrows show representative weighted contributions to nearby grid centers on either side of the boundary, rather than flow, force or normals. All grid panels show the same physical window and selected marker; the illustrated $h$ denotes $H_l$, and the highlighted kernel footprint widens in physical space as $H_l$ grows. The right-hand groups form $E_i^{(l)}$: weight sum, normalized weight sum, and the separately normalized $G_j$ and $D_j$ moments in Equation~\eqref{eq:encoding}. Arc lengths enter the fixed weights, not the feature network. Source and occupancy enter through the separate volume path. Geometry and colors are schematic; no boundary constraint is enforced by this transfer. Appendix~\ref{app:architecture} gives the channel definitions.}
\label{fig:ibtransfer}
\end{figure}

Figure~\ref{fig:ibtransfer} follows the boundary information from marker features to grid fields. The same markers are used at every computational scale; only the transfer stencil changes with the grid spacing.
For the tested all-Dirichlet setting, write the complete marker feature vector as
\begin{equation}
z_j=[G_j,D_j]=\psi_{\theta_E}(X_j,n_j,q_j),
\qquad q_j=g_j/S,
\label{eq:tokens}
\end{equation}
where $S>0$ is the fixed common scale specified by the training index and used by both predictors. Validation and test data do not determine it. The encoder is shared across markers and levels. The geometry group $G_j$ depends on marker geometry and the fixed boundary-type attributes; the boundary-value group $D_j$ combines $q_j$ with geometry. Both groups contain explicit channels alongside learned features, including the orientation--value channels $q_jn_j$ in $D_j$. Appendix~\ref{app:architecture} gives the channel definitions and the conditions under which geometry features can be cached.

A fixed immersed-boundary-inspired stencil places these features near the boundary. For level $l$, let $\mathcal I_l$ index all cell centers in the computational box, including centers outside $\Omega$. Define
\begin{equation}
\begin{aligned}
\kappa_{ij}^{(l)}
&=\phi\!\left(\frac{x_{i,1}^{(l)}-X_{j,1}}{H_l}\right)
  \phi\!\left(\frac{x_{i,2}^{(l)}-X_{j,2}}{H_l}\right),\\
a_{ij}^{(l)}
&=\frac{\ell_j}{H_l}
\frac{\kappa_{ij}^{(l)}}{\sum_{k\in\mathcal I_l}\kappa_{kj}^{(l)}},
\qquad m_i^{(l)}=\sum_j a_{ij}^{(l)}.
\end{aligned}
\label{eq:weights}
\end{equation}
Here $\phi$ is the fixed compact-support Peskin kernel. Its footprint is a square of side $4H_l$, reaching at most four grid centers per coordinate. The footprint grows in physical space on coarser grids while remaining local in grid units. The column denominator handles truncation at the outer box, and the arc weights make the sum depend on represented boundary measure rather than marker count. In particular, $H_l\sum_i a_{ij}^{(l)}=\ell_j$. Arc lengths enter this transfer, rather than the marker feature network.

The boundary field at each grid center is
\begin{equation}
E_i^{(l)}=
\left[
 m_i^{(l)},\quad
 \frac{m_i^{(l)}}{m_i^{(l)}+\eps},\quad
 \frac{\sum_j a_{ij}^{(l)}z_j}{m_i^{(l)}+\eps}
\right],\qquad \eps>0.
\label{eq:encoding}
\end{equation}
The first entry is the deposited boundary weight, the second its normalized weight sum, and the last the normalized geometry and boundary-value features. All entries are zero where no marker contributes. The boundary weight $m_i^{(l)}$ is distinct from occupancy $\chi_i^{(l)}$: one measures deposited boundary support and the other sampled interior occupancy. Every level receives a new transfer from the original markers at its own $H_l$, rather than a pooled copy of the finest boundary field. Changing an arc weight changes both the feature sum and its normalization; it need not scale the final feature proportionally.

\subsection{Multilevel prediction and output interpolation}
The volume field $V_l$ contains occupancy, the zero-extended normalized source $\rho=-f/S$, grid coordinates and spacing, together with the fixed coefficient channels. Source and occupancy are averaged separately on coarser grids. This retains their block means while discarding source variation within each block. Boundary fields are transferred directly from the original markers.

\begin{figure}[htbp]
\centering
\includegraphics[width=\linewidth]{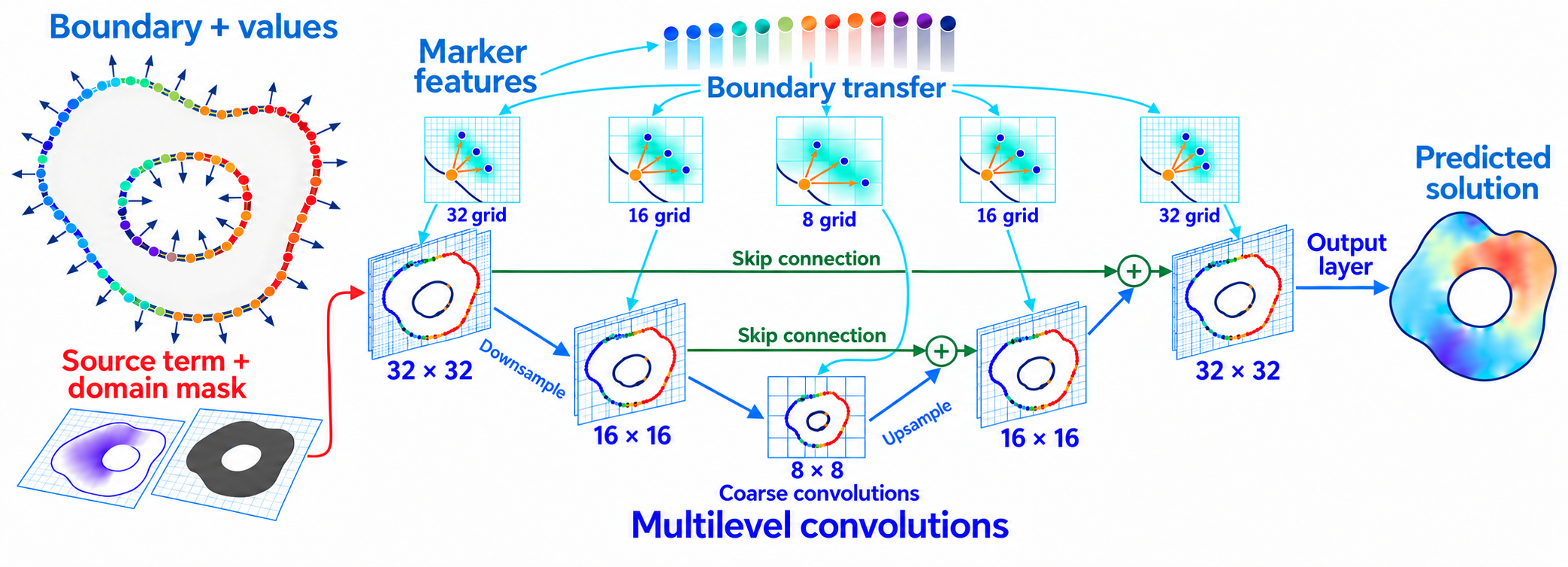}
\caption{Architecture of the Boundary-to-Grid Multiscale Operator (BGMO). Figure~\ref{fig:ibtransfer} expands the marker-feature and boundary-transfer stage: the repeated fine and intermediate insets reuse their level's field, with fresh transfer from markers at each distinct spacing. Blue arrows show down/coarse/up processing; green skips add downward hidden states to the upward path. For clarity, the artwork omits decoder input lifts, local residual connections, repeated volume inputs and direct fine/coarse boundary inputs to the head; all are retained in the model. The output layer produces a finest-grid field, followed by the query and physical rescaling in Equation~\eqref{eq:operator}. Orange arrows denote feature deposition, with full-box targets on both sides of the boundary. Meshes and solution colors are schematic. Appendix~\ref{app:architecture} gives the exact operations.}
\label{fig:interfaces}
\end{figure}

Writing $E_l$ for the complete boundary field $\{E_i^{(l)}\}_i$, the response network receives $\{V_l,E_l\}_{l=0}^{L}$, propagates hidden features down and up the grid hierarchy, and returns a scalar field on the finest computational grid. Figure~\ref{fig:interfaces} places the encoder within this complete predictor. Boundary fields enter the hidden computation at every level; the finest and coarsest boundary fields also enter the output head directly. The coarse convolutional stack permits information to travel across the box, and the upward path combines that response with finer hidden states. Thus local deposition places the inputs; the convolutional response learns their nonlocal effect. The full recurrence and tensor dimensions are specified in Appendix~\ref{app:architecture}.

The response network outputs normalized solution values. The physical prediction is
\begin{equation}
\widehat u(y_r)=
S\left[Q_{\mathcal Y}
F_{\theta_R}\!\left(\{V_l,E_l\}_{l=0}^{L}\right)\right]_r.
\label{eq:operator}
\end{equation}
The fixed query operator $Q_{\mathcal Y}$ uses cell-center interpolation with one-sided extrapolation in the outer half-cells. Denser queries sample the predicted grid field without adding grid degrees of freedom. Training minimizes mean per-field relative squared error against discrete reference solutions; reported mean relative error uses the separate aggregation defined in Section~\ref{sec:datasets}. Prediction uses the trained network without a PDE solve or residual correction.

The transfer kernel and convolutional blocks are established components. Here they provide a predictor with direct boundary input at every grid scale. Boundary values enter as features, so the architecture does not enforce an exact Dirichlet trace or load linearity. Denser queries sample the same finite computational field; convergence to the continuous PDE solution is not established by query refinement alone.

\FloatBarrier
\section{Experimental setup}
\label{sec:datasets}
\begin{figure}[htbp]
\centering
\includegraphics[width=\linewidth]{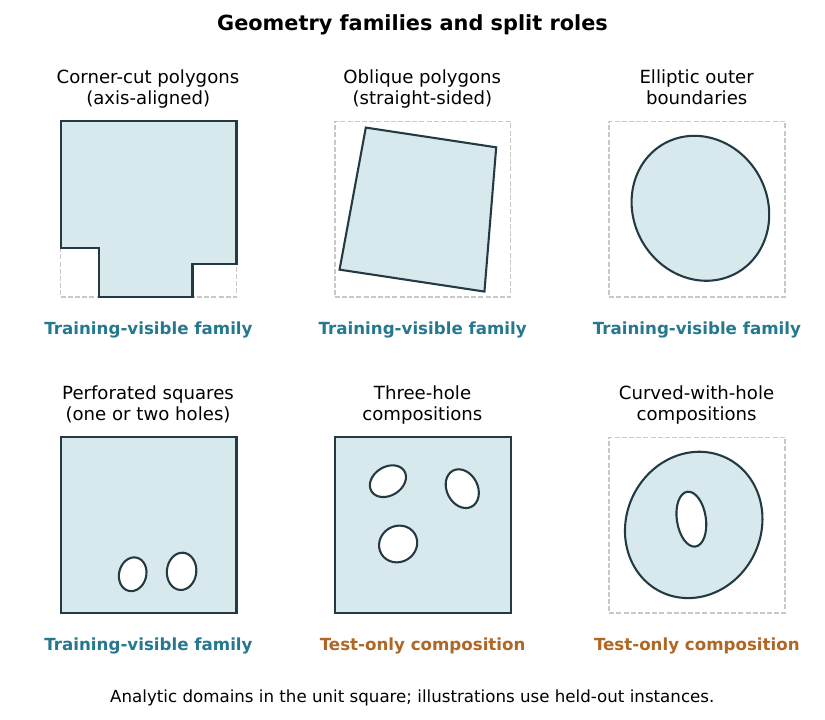}
\caption{All geometry families used in the experiments. The four training-visible laws are axis-aligned corner-cut polygons, oblique straight-sided polygons, ellipses and squares with one or two elliptical holes. The two test-only compositions are squares with three holes and elliptic outer boundaries with one hole. Each panel shows the first held-out domain by local identifier from its family, independently of prediction errors; the labels describe whether the geometry law appears in training, not whether the illustrated instance is a training example. Dashed outlines mark the unit-square reference box. The cut and oblique families contain straight boundary segments and must not be confused with the curved or perforated families. Appendix~\ref{app:data} specifies the sampling laws.}
\label{fig:domainfamilies}
\end{figure}

We use synthetic constant-coefficient Dirichlet Poisson problems with changing geometry and loads. The four training-visible geometry families are axis-aligned corner-cut polygons, oblique straight-sided polygons, elliptic outer boundaries and perforated squares (Figure~\ref{fig:domainfamilies}). Corner-cut polygons are the family called \emph{aligned} in the data generator; oblique polygons are rotated trapezoids. The composition test adds three-hole squares and elliptic domains with a hole, which are absent from training. Evaluation separates new domains from these families from new combinations of curved and perforated geometry. All accepted domains have connected active-center graphs. The compared models learn from training-resolution data; finer evaluation adds no supervision or parameter updates. In the primary paired-resolution experiment, $N=N_{\mathrm{obs}}=N_{\mathrm{out}}$ is 32 or 64. BGMO and BG-FNO keep the finest computational grid fixed at $M=32$; BGMO uses the $32/16/8$ hierarchy. Sources and boundary values vary across examples; discrete reference solutions are prepared offline. Exact geometry laws, loads, splits, normalization and reference checks are given in Appendices~\ref{app:data} and~\ref{app:protocol}.

The primary BGMO/BG-FNO evaluation and supplemental GINO evaluation use the same test cohort. The contextual transport-baseline study in Appendix~\ref{app:olderbaselines} uses a separate test cohort. Both draw on the geometry and load laws described here, but their physical domains are not interchangeable. We report their results in separate tables and figures.

The original BGMO/BG-FNO models and evaluation procedure were fixed before the primary test cohort was accessed. GINO was subsequently added as a frozen-model supplement on that already-opened cohort; it is not a new blind confirmation. The GINO fits and selection predate its evaluation on these domains. All prescribed cases are included, and the supplement makes no test-driven updates or checkpoint replacements.

The primary metric averages relative $L^2$ error across random fields and physical domains with families weighted equally. The training objective averages per-field relative \emph{squared} error; these aggregations are distinct. Manufactured controls are checked separately from the random-load metric. Paired resolutions share the same physical geometry. Finer evaluation changes observations, output queries and discrete references together unless a diagnostic explicitly holds them fixed.

\paragraph{Propagation control.}\label{sec:propagationcontrol}
The BG-FNO control uses the same marker-encoder architecture, source projection and output query, with separately trained parameters, and replaces the multilevel convolutional response with Fourier propagation. This comparison evaluates the complete trained predictors; independently learned encoders and unequal capacities prevent attributing their error difference to a single component. Exact architectures and fitting protocols are given in the appendix.

\section{Experiments}
\label{sec:experiments}
We first compare BGMO and BG-FNO on the primary test cohort under a common training and model-selection protocol, then report their inference costs. We include the frozen GINO supplement on the same cohort and discuss its distinct representation. Contextual results from the separate transport-baseline cohort are placed in the appendix. Fixed curved and perforated examples then show BGMO/BG-FNO spatial prediction errors. Supporting discrete-residual checks are given in Appendix~\ref{app:spatial}. The appendix specifies the fitting, adaptation and evaluation procedures.

\subsection{Accuracy under common training and model selection}
\label{sec:latestfrozen}
\begin{figure}[htbp]
\centering
\includegraphics[width=\linewidth]{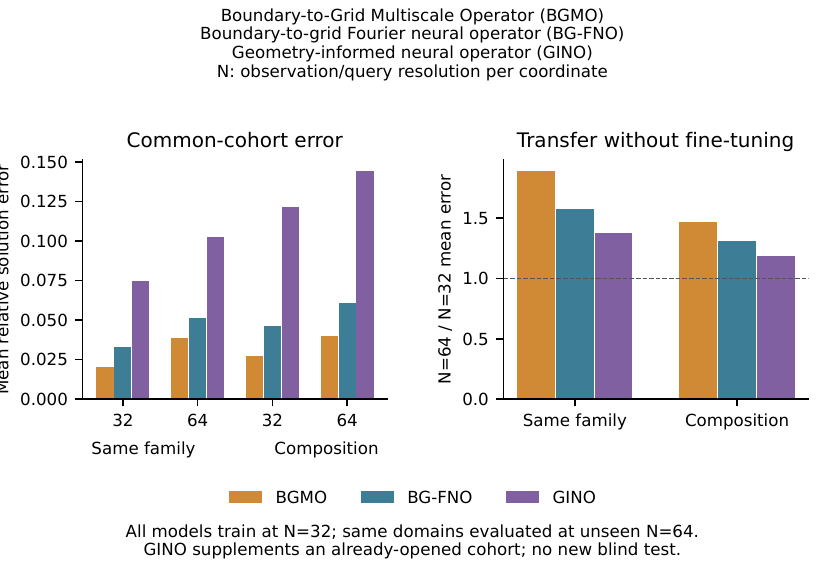}
\caption{Common-cohort solution errors and transfer from training resolution to an unseen observation/query resolution. BGMO denotes the Boundary-to-Grid Multiscale Operator; BG-FNO denotes the boundary-to-grid Fourier neural operator and GINO the geometry-informed neural operator adaptation. All train at $N=32$; $N=64$ uses no fine-tuning and changes observations, queries and references together. The computational grids stay fixed. GINO is a supplemental comparison on the previously opened confirmation cohort. The ratios compare each model with its own $N=32$ error and do not estimate continuous-solution convergence.}
\label{fig:latestaccuracy}
\end{figure}

BGMO has lower mean relative solution error than the specified boundary-to-grid Fourier neural operator (BG-FNO) and geometry-informed neural operator (GINO) adaptation in every same-family/composition and observation-resolution group (Table~\ref{tab:currentperformance}; Figure~\ref{fig:latestaccuracy}). The three predictors share the training set, physical normalization, supervised loss, data-order seeds, validation selection rule and prescribed update budget. Their capacities and geometry representations differ. This compares complete predictors and does not isolate an architectural component or reproduce all configurations of the published methods.

GINO is a supplemental frozen-model comparison on the confirmation domains already evaluated by BGMO and BG-FNO, rather than a new blind test. Its checkpoints were trained and selected independently of these test results, and no test-driven fitting, checkpoint replacement or case exclusion was performed. All three methods were evaluated on the same physical domains, loads and discrete references. Appendix~\ref{app:ginosupplement} specifies the supplement and its relation to the original evaluation.

\begin{table}[htbp]
\centering\small
\caption{Mean relative solution errors on the common confirmation cohort. BGMO is the Boundary-to-Grid Multiscale Operator, BG-FNO the boundary-to-grid Fourier neural operator, and GINO the geometry-informed neural operator adaptation. Models train at $N=32$; $N=64$ changes observations, queries and discrete references without fine-tuning. Means average four random-field errors, physical domains, equally weighted families and scalar errors from two independently fitted seeds; predictions are not ensembled. GINO is supplemental evaluation on an already-opened cohort, not an independent blind test. Capacities and encoders are unequal.}
\label{tab:currentperformance}
\begin{tabular}{@{}llrrr@{}}
\toprule
Cohort & $N$ & BGMO & BG-FNO & GINO\\
\midrule
Same family & 32 & 0.020367 & 0.032675 & 0.074521\\
Same family & 64 & 0.038504 & 0.051541 & 0.102414\\
Composition & 32 & 0.027092 & 0.046109 & 0.121222\\
Composition & 64 & 0.039760 & 0.060523 & 0.144215\\
\bottomrule
\end{tabular}
\end{table}

BGMO has lower error after random-field and seed averaging on every paired physical domain, relative to both controls. This does not imply improvement for every individual load: BG-FNO-favorable fields remain in the original paired comparison. The appendix retains those exceptions and the original conditional geometry-resampling intervals. These intervals describe variation in the evaluated domains with fitted checkpoints fixed; they exclude training-split, optimization and selection uncertainty.

All models are trained and selected only at $N=32$. At the finer $N=64$ observation/query resolution, which was not used in training, their mean errors increase without fine-tuning. Every BGMO and GINO physical-domain mean worsens across this transfer, including all 160 domains; BG-FNO worsens on all composition domains and most same-family domains. BGMO retains lower absolute errors but has the largest proportional increase from its own $N=32$ result. Observations, output queries and discrete references change together while computational grids remain fixed. This experiment does not isolate training/test resolution mismatch, one sampling mechanism or any other factor as the sole cause, and it does not establish convergence to the continuous equation.

\subsection{Prepared inference cost}
\label{sec:revisioncosts}
We measure all three fitted predictors on the same prepared six-field workloads and graphics processor in the common-cohort supplement. Geometry and normalized device-resident loads are reused. Each synchronized call includes learned conditioning, source and boundary feature computation, network response, query evaluation, physical rescaling and output transfer to host memory. New-geometry preparation, input normalization/transfer, archive access, checkpoint loading and process startup are outside this interval.

\begin{table}[htbp]
\centering\small
\caption{Prepared six-field inference on the common cohort. BGMO is the Boundary-to-Grid Multiscale Operator; BG-FNO is the boundary-to-grid Fourier neural operator and GINO the geometry-informed neural operator adaptation. $N$ is the observation/query resolution. Time is pooled mean synchronized wall time in milliseconds. Memory is maximum allocated graphics-processor tensor memory in mebibytes (MiB), measured from geometry preparation through warmup and timed calls, a wider window than the application timer. Reserved pools, driver and device-context memory are excluded. These are single-model calls pooled over two fitted seeds, not ensemble latency or minimum deployment requirements.}
\label{tab:currentcostmain}
\begin{tabular}{@{}lrrrr@{}}
\toprule
 & \multicolumn{2}{c}{Same family} & \multicolumn{2}{c}{Composition}\\
Model & $N=32$ & $N=64$ & $N=32$ & $N=64$\\
\midrule
\multicolumn{5}{@{}l}{Mean time (milliseconds)}\\
BGMO & 9.207 & 8.896 & 9.272 & 9.497\\
BG-FNO & 8.719 & 8.225 & 8.738 & 8.670\\
GINO & 9.695 & 15.301 & 9.619 & 14.638\\
\midrule
\multicolumn{5}{@{}l}{Peak allocated memory (MiB)}\\
BGMO & 18.04 & 18.34 & 18.07 & 18.40\\
BG-FNO & 20.34 & 20.63 & 20.36 & 20.70\\
GINO & 92.74 & 337.19 & 88.78 & 320.14\\
\bottomrule
\end{tabular}
\end{table}

\begin{figure}[htbp]
\centering
\includegraphics[width=\linewidth]{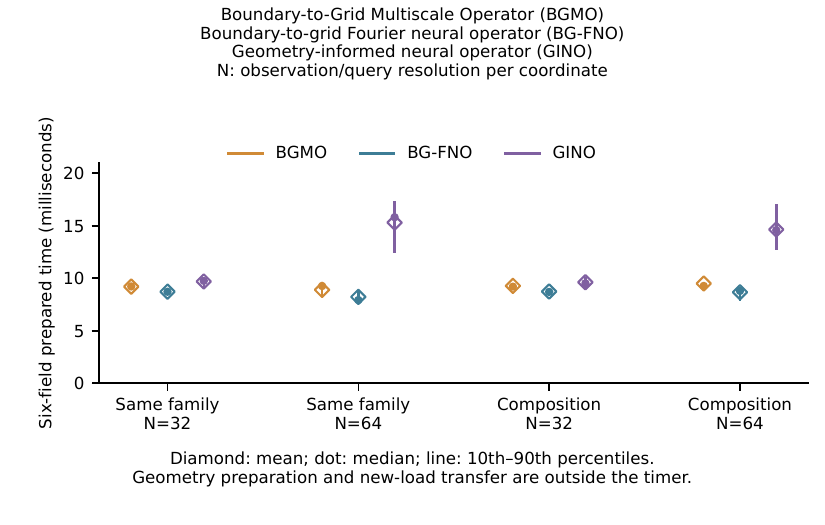}
\caption{Prepared six-field inference for the Boundary-to-Grid Multiscale Operator (BGMO), boundary-to-grid Fourier neural operator (BG-FNO) and geometry-informed neural operator (GINO) adaptation. Markers show means and medians; ranges are empirical 10th--90th percentiles over selected domains, fitted seeds and repeats, not confidence intervals. Each model trains at $N=32$; $N=64$ changes observations and output queries without fine-tuning. Preparation, new-load normalization/input transfer, archive access and startup are excluded.}
\label{fig:currentcosts}
\end{figure}

BGMO has fewer parameters than either control but slower mean prepared inference than BG-FNO in every measured group. GINO has the largest measured latency and allocated memory, with a larger increase at the unseen $N=64$ observation/query resolution. Figure~\ref{fig:currentcosts} shows the measured timing distributions; their empirical ranges are not confidence intervals. Appendix~\ref{app:ginosupplement} gives repetition counts, quantiles and memory scope. These measurements do not provide a controlled training-speed, cold-start, total deployment-cost or energy comparison.

\subsection{Geometry representation and the GINO comparison}
\label{sec:broaderbaselines}
The common-cohort GINO comparison tests a different way to connect irregular observations to Cartesian computation. Separate graph integral transforms encode volume sources and boundary values onto a latent grid; a Fourier network predicts latent features, and another graph transform evaluates the output queries. The adaptation uses published software components with task-specific inputs, neighborhoods and widths. It is an independently trained complete predictor, not an original-author checkpoint or an isolated comparison of transfer kernels.

Under the common fitting and selection protocol, BGMO has lower mean solution error than this GINO adaptation in all geometry families and both evaluation resolutions. The ordering also holds for the two fitted-seed aggregate errors separately. Composition errors are larger than same-family means for each predictor, but these sampled domains and loads do not isolate topology as a cause. The representation, capacity and response network vary together. Appendix~\ref{app:ginosupplement} gives per-family results and exact scope.

The prepared inference measurements show increasing GINO latency and memory when transferring from training-resolution observations and queries to $N=64$. Its graph neighborhoods involve more observations and queries even though the latent grid remains fixed. These are observed costs of the tested implementation, not a general complexity or performance claim about the published GINO method. The geometric generalization and accuracy findings do not imply that the resolution-transfer degradation has been solved.

For context, Appendix~\ref{app:olderbaselines} retains the transport-based control and other baseline results on a separate cohort. That local transport reconstruction uses different regularization and a geometry-dependent latent grid. Its numbers are not entered into the common-cohort ranking; no missing result is inferred through a shared BG-FNO comparator.

\subsection{Predictions on perforated and curved domains}
\label{sec:carrier}
We examine spatial errors on three fixed domains: a three-hole composition, a curved domain with a hole, and a same-family domain with two holes. The domains were chosen by family and identifier before extracting the predictions, without ranking their errors. Both models are evaluated on the same physical load and discrete reference at each resolution, using a fixed random field and optimization seed. Both predictors train only at $N=32$; evaluation at the unseen $N=64$ observation/query resolution uses no fine-tuning. Observations, queries and discrete references change together while the computational hierarchy remains fixed. Appendix~\ref{app:spatial} gives the case identifiers and selection procedure. These examples illustrate individual predictions rather than the distribution of errors over the test cohort.

\begin{figure}[htbp]
\centering
\includegraphics[width=\linewidth]{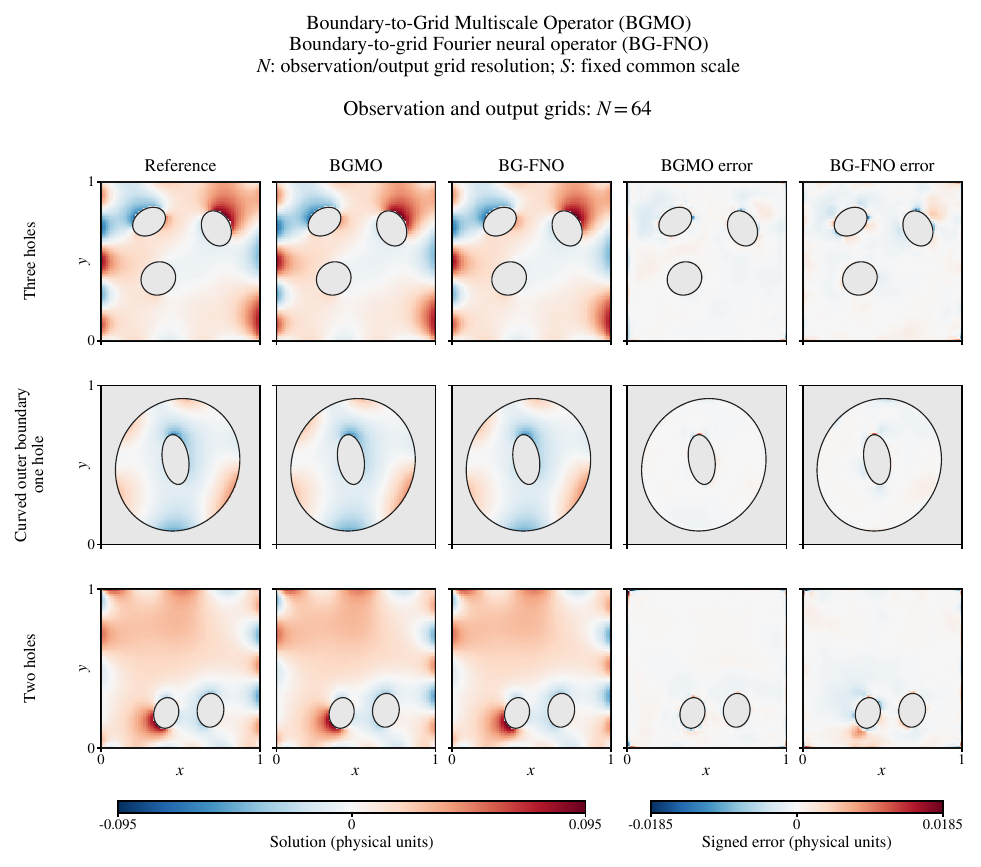}
\caption{Predictions and signed errors relative to the discrete reference at $N_{\mathrm{obs}}=N_{\mathrm{out}}=64$, with the computational grid fixed at $M=32$. Rows show the three-hole, curved-with-hole and two-hole domains. Both models use the same physical loads and references. The paired $N=32$ maps in Appendix~\ref{app:spatial} use the same domains, loads and color scales. Observation samples, output points and discrete references change together under refinement.}
\label{fig:currenterror64}
\end{figure}

\paragraph{Prediction errors.}
Let $u_N^{\rm ref}$ be the discrete reference solution and $\widehat u_N$ the prediction evaluated at the same active centers. The signed error is
\[
e_N=\widehat u_N-u_N^{\rm ref}.
\]
Figure~\ref{fig:currenterror64} shows the reference, both predictions and their signed errors at the finer observation/query resolution, in physical solution units. The paired training-resolution maps are given in Appendix~\ref{app:spatial}. The solution panels share one color scale and the error panels share another across all cases, resolutions and models. Analytic boundaries are overlaid, and exterior regions and holes are masked. Appendix~\ref{app:spatial} reports the corresponding relative solution errors, $\|e_N\|_2/\|u_N^{\rm ref}\|_2$. All selected cases are retained, and the exported fields are checked against the saved evaluation scores.

BGMO has lower relative solution error than BG-FNO on all three fine-resolution examples. For these physical domains, refining observations and queries from $N=32$ to $N=64$ increases both models' errors; Appendix~\ref{app:spatial} gives the paired coarse-resolution maps and quantitative values. These are individual examples, not a representative sample. Lower solution error does not guarantee a smaller residual in the discrete reference equations: the fine two-hole example has lower BGMO solution error but a larger relative residual. Appendix~\ref{app:spatial} defines this residual and provides the supporting table and maps.

\FloatBarrier
\section{Discussion}
\label{sec:discussion}
BGMO makes the connection between boundary observations and multiscale Cartesian computation explicit. Local, arc-length-weighted transfer supplies spatial features at each grid scale, while the convolutional network propagates their influence through the domain. The matched comparison supports the resulting predictor relative to the specified boundary-encoded BG-FNO. It does not identify whether the error difference comes from the encoder, repeated boundary input, multilevel propagation or their interaction, because encoder weights are fitted independently and capacities differ.

The supplemental common-cohort comparison favors BGMO over the tested GINO adaptation in mean solution error under the common fitting protocol. It concerns fixed task-adapted predictors with unequal capacities and encoders, and uses a cohort already opened for the original BGMO/BG-FNO evaluation. It does not establish component causality or the general performance of published GINO configurations. The transport reconstruction remains a separate-cohort context with different regularization and supplies no direct BGMO-versus-transport ranking.

The gain in mean solution accuracy comes with measurable limits. Some individual loads favor BG-FNO, transfer from training at $N=32$ to unseen $N=64$ observations and queries without fine-tuning increases all three models' mean errors, and BGMO's prepared inference is slower despite its smaller parameter count. The perforated example also shows that smaller solution error need not give a smaller residual in the reference equations (Appendix~\ref{app:spatial}). Source averaging discards within-block variation, and interpolation samples a fixed computational field. The architecture imposes neither an exact Dirichlet trace nor load linearity. The present experiments do not separate the causes of the observed refinement degradation or establish accurate gradients and fluxes.

The benchmark covers specified synthetic constant-coefficient Dirichlet Poisson problems. The geometric compositions extend evaluation beyond the training families without establishing accuracy for arbitrary topology or narrow gaps. Other equations, coefficients, boundary conditions and load distributions remain untested. The uncertainty intervals condition on two fitted seeds per model and one training split, excluding optimization and selection variability. No controlled training-time comparison was performed, so the results do not establish a training-speed or total-learning-cost advantage. New independently held-out cohorts, repeated training splits and directly matched optimal-transport comparisons are needed to assess generality.

\section{Conclusion}
\method{} transfers boundary marker features directly to Cartesian grids at several scales and combines them with multilevel convolutional prediction. Under matched training and model selection, it has lower mean test error than the specified boundary-encoded BG-FNO, with fewer parameters and slower prepared inference. Refinement degradation and the absence of exact boundary constraints limit what this accuracy gain establishes. The same-cohort frozen GINO supplement also favors BGMO in mean error, without constituting a new blind test or isolating an individual mechanism. The construction connects irregular boundary observations to structured computation; its individual mechanisms and broader physical applicability require further evidence.
\section*{Use of artificial intelligence}
The implementation and writing of this work were aided by ChatGPT 6.
\section*{Reproducibility scope}
The appendix specifies the architectures, data laws, training protocol, error aggregation and inference-timing procedure. The TeX package contains the manuscript and all displayed figures. Full numerical reproduction requires the training datasets and model checkpoints, which are not included in that package.
\clearpage
\bibliographystyle{plainnat}
\bibliography{references}

@inproceedings{li2021fno,
  title={{Fourier} Neural Operator for Parametric Partial Differential Equations},
  author={Li, Zongyi and Kovachki, Nikola and Azizzadenesheli, Kamyar and Liu, Burigede and Bhattacharya, Kaushik and Stuart, Andrew and Anandkumar, Anima},
  booktitle={International Conference on Learning Representations},
  year={2021},
  url={https://arxiv.org/abs/2010.08895}
}

@article{kovachki2023neural,
  title={Neural Operator: Learning Maps Between Function Spaces With Applications to {PDEs}},
  author={Kovachki, Nikola and Li, Zongyi and Liu, Burigede and Azizzadenesheli, Kamyar and Bhattacharya, Kaushik and Stuart, Andrew and Anandkumar, Anima},
  journal={Journal of Machine Learning Research},
  volume={24}, number={89}, pages={1--97}, year={2023},
  url={https://jmlr.org/papers/v24/21-1524.html}
}

@article{lu2021deeponet,
  title={Learning nonlinear operators via {DeepONet} based on the universal approximation theorem of operators},
  author={Lu, Lu and Jin, Pengzhan and Pang, Guofei and Zhang, Zhongqiang and Karniadakis, George Em},
  journal={Nature Machine Intelligence}, volume={3}, pages={218--229}, year={2021},
  doi={10.1038/s42256-021-00302-5},
  url={https://doi.org/10.1038/s42256-021-00302-5}
}

@article{li2023geofno,
  title={{Fourier} Neural Operator with Learned Deformations for {PDEs} on General Geometries},
  author={Li, Zongyi and Huang, Daniel Zhengyu and Liu, Burigede and Anandkumar, Anima},
  journal={Journal of Machine Learning Research}, volume={24}, number={388}, pages={1--26}, year={2023},
  url={https://jmlr.org/papers/v24/23-0064.html}
}

@inproceedings{li2023gino,
  title={Geometry-Informed Neural Operator for Large-Scale {3D PDEs}},
  author={Li, Zongyi and Kovachki, Nikola Borislavov and Choy, Chris and Li, Boyi and Kossaifi, Jean and Otta, Shourya Prakash and Nabian, Mohammad Amin and Stadler, Maximilian and Hundt, Christian and Azizzadenesheli, Kamyar and Anandkumar, Anima},
  booktitle={Advances in Neural Information Processing Systems}, volume={36}, year={2023},
  url={https://proceedings.neurips.cc/paper_files/paper/2023/hash/70518ea42831f02afc3a2828993935ad-Abstract-Conference.html}
}

@inproceedings{raonic2023cno,
  title={Convolutional Neural Operators for robust and accurate learning of {PDEs}},
  author={Raoni{\'c}, Bogdan and Molinaro, Roberto and De Ryck, Tim and Rohner, Tobias and Bartolucci, Francesca and Alaifari, Rima and Mishra, Siddhartha and de B{\'e}zenac, Emmanuel},
  booktitle={Advances in Neural Information Processing Systems}, volume={36}, year={2023},
  url={https://arxiv.org/abs/2302.01178}
}

@inproceedings{bartolucci2023reno,
  title={Representation Equivalent Neural Operators: a Framework for Alias-free Operator Learning},
  author={Bartolucci, Francesca and de B{\'e}zenac, Emmanuel and Raoni{\'c}, Bogdan and Molinaro, Roberto and Mishra, Siddhartha and Alaifari, Rima},
  booktitle={Advances in Neural Information Processing Systems}, volume={36}, year={2023},
  url={https://proceedings.neurips.cc/paper_files/paper/2023/hash/dc35c593e61f6df62db541b976d09dcf-Abstract-Conference.html}
}

@inproceedings{he2024mgno,
  title={{MgNO}: Efficient Parameterization of Linear Operators via Multigrid},
  author={He, Juncai and Liu, Xinliang and Xu, Jinchao},
  booktitle={International Conference on Learning Representations}, year={2024},
  url={https://openreview.net/forum?id=8OxL034uEr}
}

@article{wen2025gaot,
  title={Geometry Aware Operator Transformer as an Efficient and Accurate Neural Surrogate for {PDEs} on Arbitrary Domains},
  author={Wen, Shizheng and Kumbhat, Arsh and Lingsch, Levi and Mousavi, Sepehr and Zhao, Yizhou and Chandrashekar, Praveen and Mishra, Siddhartha},
  journal={arXiv preprint arXiv:2505.18781}, year={2025},
  note={Version 4, January 2026},
  url={https://arxiv.org/abs/2505.18781v4}
}

@article{peskin2002ib,
  title={The immersed boundary method},
  author={Peskin, Charles S.},
  journal={Acta Numerica}, volume={11}, pages={479--517}, year={2002},
  doi={10.1017/S0962492902000077},
  url={https://doi.org/10.1017/S0962492902000077}
}

@inproceedings{wang2024beno,
  title={{BENO}: Boundary-embedded Neural Operators for Elliptic {PDEs}},
  author={Wang, Haixin and Li, Jiaxin and Dwivedi, Anubhav and Hara, Kentaro and Wu, Tailin},
  booktitle={International Conference on Learning Representations}, year={2024},
  url={https://arxiv.org/abs/2401.09323}
}

@article{mousavi2026extensions,
  title={Imposing Boundary Conditions on Neural Operators via Learned Function Extensions},
  author={Mousavi, Sepehr and Mishra, Siddhartha and De Lorenzis, Laura},
  journal={arXiv preprint arXiv:2602.04923}, year={2026},
  url={https://arxiv.org/abs/2602.04923v2}
}

@article{li2025otno,
  title={Geometric Operator Learning with Optimal Transport},
  author={Li, Xinyi and Li, Zongyi and Kovachki, Nikola and Anandkumar, Anima},
  journal={Journal of Machine Learning Research},
  volume={26},
  number={282},
  pages={1--38},
  year={2025},
  url={https://jmlr.org/papers/v26/25-1380.html}
}

@inproceedings{liu2023dafno,
  title={Domain Agnostic {Fourier} Neural Operators},
  author={Liu, Ning and Jafarzadeh, Siavash and Yu, Yue},
  booktitle={Advances in Neural Information Processing Systems},
  volume={36},
  year={2023},
  url={https://proceedings.neurips.cc/paper_files/paper/2023/hash/940a7634dab556b67af15bacd337f7db-Abstract-Conference.html}
}

@inproceedings{hao2023gnot,
  title={{GNOT}: A General Neural Operator Transformer for Operator Learning},
  author={Hao, Zhongkai and Wang, Zhengyi and Su, Hang and Ying, Chengyang and Dong, Yinpeng and Liu, Songming and Cheng, Ze and Song, Jian and Zhu, Jun},
  booktitle={Proceedings of the 40th International Conference on Machine Learning},
  series={Proceedings of Machine Learning Research},
  volume={202},
  pages={12556--12569},
  year={2023},
  publisher={PMLR},
  url={https://proceedings.mlr.press/v202/hao23c.html}
}

@inproceedings{liu2023nuno,
  title={{NUNO}: A General Framework for Learning Parametric {PDEs} with Non-Uniform Data},
  author={Liu, Songming and Hao, Zhongkai and Ying, Chengyang and Su, Hang and Cheng, Ze and Zhu, Jun},
  booktitle={Proceedings of the 40th International Conference on Machine Learning},
  series={Proceedings of Machine Learning Research},
  volume={202},
  pages={21658--21671},
  year={2023},
  publisher={PMLR},
  url={https://proceedings.mlr.press/v202/liu23o.html}
}

@article{liu2024spectral,
  title={Mitigating spectral bias for the multiscale operator learning},
  author={Liu, Xinliang and Xu, Bo and Cao, Shuhao and Zhang, Lei},
  journal={Journal of Computational Physics},
  volume={506},
  pages={112944},
  year={2024},
  doi={10.1016/j.jcp.2024.112944},
  url={https://doi.org/10.1016/j.jcp.2024.112944}
}

@article{jin2022mionet,
  title={{MIONet}: Learning multiple-input operators via tensor product},
  author={Jin, Pengzhan and Meng, Shuai and Lu, Lu},
  journal={SIAM Journal on Scientific Computing},
  volume={44},
  number={6},
  pages={A3490--A3514},
  year={2022},
  doi={10.1137/22M1477751},
  url={https://doi.org/10.1137/22M1477751}
}

@article{xiao2024varyingmionet,
  title={Learning solution operators of {PDEs} defined on varying domains via {MIONet}},
  author={Xiao, Shanshan and Jin, Pengzhan and Tang, Yifa},
  journal={arXiv preprint arXiv:2402.15097},
  year={2024},
  url={https://arxiv.org/abs/2402.15097v2},
  note={Version 2, March 2024}
}

@article{xiao2026deformation,
  title={A deformation-based framework for learning solution mappings of {PDEs} defined on varying domains},
  author={Xiao, Shanshan and Jin, Pengzhan and Tang, Yifa},
  journal={SIAM Journal on Numerical Analysis},
  volume={64},
  number={2},
  pages={537--564},
  year={2026},
  doi={10.1137/24M171499X},
  url={https://doi.org/10.1137/24M171499X}
}

@article{hu2025manifold,
  title={Manifold function encoder: Identifying different functions defined on different manifolds},
  author={Hu, Jun and Jin, Pengzhan and Zhang, Weijun},
  journal={arXiv preprint arXiv:2512.20227},
  year={2025},
  url={https://arxiv.org/abs/2512.20227v1}
}
\clearpage
\appendix
\section{Notation and units}
\label{app:notation}
The Boundary-to-Grid Multiscale Operator (BGMO) is compared with a boundary-to-grid Fourier neural operator (BG-FNO) for the Poisson partial differential equation (PDE) with Dirichlet boundary conditions. The supplemental comparison also uses a geometry-informed neural operator (GINO) adaptation.

The observation and Cartesian output resolutions are $N_{\mathrm{obs}}$ and $N_{\mathrm{out}}$. In the paired-resolution comparisons, $N=N_{\mathrm{obs}}=N_{\mathrm{out}}$. The finest computational grid has $M$ centers per coordinate; its levels are $l=0,\ldots,L$, with $M_l=M/2^l$ and spacing $H_l=1/M_l$. BGMO uses $M=32$ and the $32/16/8$ hierarchy, including evaluation at $N_{\mathrm{obs}}=N_{\mathrm{out}}=64$. The additional baselines have the computational representations specified in Appendix~\ref{app:baselineadaptations}. Reference-discretization spacing is $h_{\mathrm{obs}}=1/N_{\mathrm{obs}}$; the $h$ drawn in the boundary-transfer illustration denotes $H_l$, rather than $h_{\mathrm{obs}}$. Output queries are $\mathcal Y=\{y_r\}$ and $Q_{\mathcal Y}$ is their fixed evaluation operator.

A marker has position $X_j$, outward domain normal $n_j$, positive represented arc length $\ell_j$ and prescribed value $g_j$. Its normalized load is $q_j=g_j/S$. Marker features are $z_j=[G_j,D_j]$; $E_l$ is their complete deposited field and $V_l$ is the volume input. Deposited boundary weight $m_i^{(l)}$ differs from interior occupancy $\chi_i^{(l)}$. Encoder and response parameters are $\theta_E$ and $\theta_R$.

Both models use the fixed normalization scale,
\begin{equation}
S=0.022292408265955087,\qquad
\rho=-f/S,\qquad q=g/S,\qquad \widetilde u=u/S.
\label{eq:app-current-units}
\end{equation}
Network outputs are multiplied by $S$ to recover physical solution values. The scale is the training index's \texttt{load\_scale}, shared by source, boundary values and solution. It is not estimated separately as a root-mean-square for any of these fields, and is used without centering or re-estimation on validation and test data. The sign in $\rho=-f/S$ converts the stated convention $\Delta u=f$ to the implementation convention for $-\Delta$.

\section{Data and discrete reference problems}
\label{app:data}
\subsection{Geometry laws}
The reference box is $[0,1]^2$. Figure~\ref{fig:domainfamilies} gives the complete six-family overview. The generator names \emph{aligned}, \emph{oblique}, \emph{curved} and \emph{holes} denote the four training and same-family evaluation laws below. In particular, \emph{aligned} denotes a corner-cut polygon rather than an uncut square; \emph{oblique} retains straight edges despite rotation. The composition-only families are \emph{three\_holes} and \emph{curved\_hole}.
\begin{itemize}
\item Axis-aligned domains remove one to three randomly selected distinct corner rectangles from the unit square. Each rectangle's width and height are independently selected from $\{2,\ldots,9\}/32$.
\item Oblique domains are centered trapezoids with base width and height uniform on $[0.66,0.88]$, top-width multiplier on $[0.7,1.12]$ and shear on $[-0.12,0.12]$. The rotation has random sign and magnitude uniform on $[0.13,0.65]$ radians. The rotated vertices are uniformly contracted if necessary to fit a centered box of half-width $0.48$.
\item Curved domains are ellipses with centers uniform on $[0.48,0.52]^2$, semiaxes independently uniform on $[0.35,0.46]$ and orientation uniform on $[-\pi,\pi]$.
\item Perforated domains remove one or two rotated elliptical holes from the unit square. Hole centers are uniform on $[0.22,0.78]^2$, semiaxes on $[0.06,0.16]$ and orientations on $[-\pi,\pi]$. If $r$ is a hole's larger semiaxis, its bounding circle must have at least $0.08$ clearance from the box. Distinct hole centers must be separated by more than the sum of their larger semiaxes plus $0.075$.
\end{itemize}
The composition test uses two further laws. Three-hole domains use the same perforated-square construction with three holes and semiaxes uniform on $[0.06,0.12]$. Curved-with-hole domains use the curved outer ellipse and one independently oriented elliptical hole, with center uniform on $[0.44,0.56]^2$ and semiaxes uniform on $[0.08,0.16]$. These combinations are excluded from the training set. The test measures generalization to new compositions within the specified geometry design, rather than to an entirely new family or arbitrary topology.

\subsection{Source and boundary laws}
For each random field, independent standard-normal coefficients define
\begin{equation}
\begin{aligned}
f_0(x,y)={}&\sum_{r=1}^{3}c_r\sin(2\pi k_{r,1}x+\alpha_{r,1})
                 \sin(2\pi k_{r,2}y+\alpha_{r,2})\\
&+c_4\exp\!\left(-\frac{\|(x,y)-\mu\|_2^2}{2\sigma^2}\right)
+c_5(x-\tfrac12)(y-\tfrac12).
\end{aligned}
\label{eq:app-current-loads}
\end{equation}
Frequencies $k_{r,d}$ are uniform on $\{1,2,3\}$, phases on $[0,2\pi]$, $\mu$ on $[0.15,0.85]^2$ and $\sigma$ on $[0.12,0.3]$. The root-mean-square on the full $32^2$ unit-box center grid is denoted $\operatorname{RMS}_{32}$. The physical source is $f=A_f f_0/\max(\operatorname{RMS}_{32}(f_0),10^{-14})$, with $A_f$ uniform on $[0.4,1.2]$. Here $\operatorname{RMS}_{32}$ uses the full $32^2$ unit-box center grid, independently of geometry and targets. The same normalization and physical parameters are used at finer observation resolution. Gaussian and polynomial terms mean that this family is not strictly Fourier bandlimited.

Every boundary loop has four independent directional profiles,
\begin{equation}
p(\xi)=A_g\,
\frac{b+\sum_{r=1}^{3}a_r\sin(2\pi\nu_r\xi+\gamma_r)}
{\max\{(b^2+\tfrac12\sum_r a_r^2)^{1/2},10^{-14}\}}.
\label{eq:app-current-boundarylaw}
\end{equation}
Here $b\sim\mathcal N(0,0.3^2)$, $a_r\sim\mathcal N(0,1)$, $\nu_r$ is uniform on $[0.5,3]$, $\gamma_r$ on $[0,2\pi]$ and $A_g$ on $[0.01,0.06]$. For the four signed Cartesian directions $e_d$, the normal-dependent blend uses
\[
w_d(n)=\frac{\max(n\cdot e_d,0)}{\sum_r\max(n\cdot e_r,0)}.
\]
Profiles for the signed $x$ directions use the $y$ coordinate; profiles for the signed $y$ directions use $x$. Hole loops have independent profiles. The principal test fields combine a random source and boundary load. The two manufactured controls are $u=0.03$ and $u=0.03\sin(\pi x)\sin(\pi y)$, with $g=u|_{\partial\Omega}$ and respectively $f=0$ or $f=-2\pi^2u$.

\subsection{Observations and geometry validity}
At resolution $N$, the active observations are box centers $(i+1/2,j+1/2)/N$ inside the analytic domain. A Cartesian ray from each active center determines its nearest analytic boundary intersection in each coordinate direction. If that crossing precedes the next active neighbor, it supplies a Dirichlet trace. All such positions, outward normals and true prescribed values are explicitly available to the predictor. Reference matrix rows, ray distances and solution labels are excluded from prediction inputs.

Markers are these ray-intersection traces. For each loop, sorted arc positions define positive arc-Voronoi weights: a marker receives half the preceding and following cyclic arc gaps. These weights sum to that loop's computed perimeter. Elliptic arc lengths use numerical quadrature on an 8,193-point angular grid. Geometry-only checks reject invalid crossings, a boundary within $10^{-4}h_{\mathrm{obs}}$ of a center, repeated traces after coordinate rounding to 13 decimals, unresolved loops with fewer than eight traces or arc measure below $10^{-10}$, and disconnected active-center graphs. Models are not scored to decide acceptance or rejection.

\subsection{Reference operator and verification}
Let $d_{i,k}$ be the distance from center $i$ to its neighbor or nearest boundary crossing in direction $k$, and $\bar k$ the opposite direction. With $\mathcal B_i$ the boundary directions, the reference system is
\begin{equation}
\begin{aligned}
w_{i,k}&=\frac{2h_{\mathrm{obs}}^2}{d_{i,k}(d_{i,k}+d_{i,\bar k})},&
A_{ii}&=\sum_k w_{i,k},\\
A_{i,j(i,k)}&=-w_{i,k}\quad(k\notin\mathcal B_i),&
b_i&=-h_{\mathrm{obs}}^2 f_i+
             \sum_{k\in\mathcal B_i}w_{i,k}g_{i,k}.
\end{aligned}
\label{eq:reference}
\end{equation}
The matrix $A$ is a generally nonsymmetric finite-difference approximation to $-h_{\mathrm{obs}}^2\Delta$. Reference solutions are computed by sparse lower--upper (LU) factorization, and their algebraic residuals are checked with an independently implemented matrix action. Twenty preselected field-0 cases are also solved by the generalized minimal residual (GMRES) method with Jacobi preconditioning, with relative tolerance $10^{-13}$, zero absolute tolerance, restart length 80 and at most 1,000 restart cycles. The iteration callback records preconditioned residual norms; acceptance is assessed using residuals of the original system.

The fresh confirmation requires 320 LU factorizations and 1,920 mixed-load right-hand-side solves. Twenty predeclared field-0 checks use GMRES: same-family local indices zero and one at both resolutions, and composition local index zero at both resolutions. Acceptance requires LU original-system relative residual at most $10^{-10}$, GMRES residual at most $10^{-13}$, successful GMRES convergence (return code zero), relative LU/GMRES solution difference at most $10^{-8}$, and constant-control relative error at most $10^{-10}$. Relative residual denominators are $\max(\|b\|_2,10^{-30})$. The inputs, linear systems, reference solutions and verification results are saved before these criteria are assessed. All prescribed reference computations completed. These checks concern the discrete systems and the specified manufactured functions, rather than continuous accuracy for every random load.

\section{Exact predictor architectures}
\label{app:architecture}
\subsection{Marker features and boundary transfer}
The marker attributes are
\[
\eta_j=[X_j,n_j,\mathbf b_j,\alpha_j,\beta_j]\in\mathbb R^9,
\qquad \mathbf b_j=(1,0,0),\quad\alpha_j=1,\quad\beta_j=0.
\]
Only the all-Dirichlet setting is tested. Two multilayer perceptrons (MLPs) form the learned parts of the geometry and boundary-value feature groups:
\begin{equation}
\begin{aligned}
G_j&=[n_j,\operatorname{MLP}_G(\eta_j),\mathbf b_j,\alpha_j,\beta_j]
      \in\mathbb R^{19},\\
D_j&=[q_j,q_jn_j,q_j\operatorname{MLP}_D(\eta_j,q_j)]
      \in\mathbb R^{15}.
\end{aligned}
\label{eq:app-marker-features}
\end{equation}
The geometry MLP has widths $9\to32\to12$ and the data MLP $10\to32\to12$, each with one sigmoid linear unit (SiLU) hidden activation. Explicit channels accompany learned channels. The data MLP receives $q_j$, so the predictor does not impose load linearity. Geometry conditioning may be reused only at fixed geometry and parameters; it becomes invalid when the encoder parameters change.

The one-dimensional fixed four-point Peskin kernel is
\begin{equation}
\phi(r)=\begin{cases}
(3-2|r|+\sqrt{1+4|r|-4r^2})/8,&|r|\leq1,\\
(5-2|r|-\sqrt{-7+12|r|-4r^2})/8,&1<|r|<2,\\
0,&|r|\geq2.
\end{cases}
\end{equation}
Let $\mathcal I_l$ contain every center of the computational box at level $l$, including those outside the physical domain. The exact transfer is
\begin{equation}
\begin{aligned}
\kappa_{ij}^{(l)}&=\phi((x_{i,1}^{(l)}-X_{j,1})/H_l)
                   \phi((x_{i,2}^{(l)}-X_{j,2})/H_l),\\
a_{ij}^{(l)}&=\frac{\ell_j}{H_l}
 \frac{\kappa_{ij}^{(l)}}{\sum_{k\in\mathcal I_l}\kappa_{kj}^{(l)}},
\qquad m_i^{(l)}=\sum_j a_{ij}^{(l)},\\
E_i^{(l)}&=\left[m_i^{(l)},\frac{m_i^{(l)}}{m_i^{(l)}+\eps},
 \frac{\sum_j a_{ij}^{(l)}G_j}{m_i^{(l)}+\eps},
 \frac{\sum_j a_{ij}^{(l)}D_j}{m_i^{(l)}+\eps}\right],
\qquad\eps=10^{-8}.
\end{aligned}
\label{eq:app-encoding}
\end{equation}
The column denominator handles truncation at the outer computational box; the row denominator averages content at a receiving center. The two weight-sum channels retain boundary-support information. A marker has at most 16 grid targets per level, within a square of side $4H_l$. There is no bound of 16 on the number of markers reaching one target. Each level transfers the original markers at its own physical spacing. All 36 channels vanish at zero support, and boundary weight is neither fractional occupancy nor calibrated uncertainty. Transfer does not impose a boundary trace constraint or substitute for propagation through the domain.

\subsection{Multilevel convolutional response}
Let $B$ denote the number of fields in a batch. Volume input is
\[
V_l=[\chi,a,c,\rho,x,y,\log_2 H_l]
\in\mathbb R^{B\times7\times M_l\times M_l},\qquad a=1,\quad c=0.
\]
Together, $V_l$ and $E_l$ supply 43 channels to a shared pointwise $43\to32$ lift $\mathcal L$. A residual block is $\mathcal R(v)=v+C_2\operatorname{SiLU}(C_1v)$, with two width-32, $3\times3$ zero-padded convolutions. Let $\mathcal A$ be $2\times2$ mean pooling and $\mathcal U$ the declared cell-center interpolation/extrapolation to the receiving grid. The complete recurrence is
\begin{equation}
\begin{aligned}
L_l&=\mathcal L([V_l,E_l]),&d_0&=\mathcal R_d(L_0),\\
d_l&=\mathcal R_d(L_l+\mathcal A d_{l-1})\quad(1\leq l\leq L),\\
U_L&=(\mathcal R_{c,4}\circ\cdots\circ\mathcal R_{c,1})(d_L),\\
U_l&=\mathcal R_u(d_l+L_l+\mathcal U U_{l+1})\quad(0\leq l<L),\\
v_M&=\mathcal H([U_0,E_0,\mathcal U E_L]).
\end{aligned}
\label{eq:fullforward}
\end{equation}
The down block shares weights across levels, as does the up block; the four coarse blocks have distinct parameters. The head $\mathcal H$ is pointwise $104\to32\to1$ with a SiLU hidden activation. Fine and coarse boundary fields therefore reach the head directly as well as entering hidden computation. There is no batch, layer or group normalization and no hard physical-domain mask after each residual block. Zero padding concerns the outer reference box. The coarse convolutions permit box-wide dependence without guaranteeing a correct elliptic response.

The marker MLPs contain 716 and 748 parameters, the input lift 1,408, each residual block 18,496 and the output head 3,393. Sharing yields six distinct residual blocks, giving
\[
716+748+1408+6(18496)+3393=117241
\]
trainable real scalars. The count includes weights multiplying constant or zero-valued input channels; it counts trainable real parameters, rather than effective model capacity on this dataset.

\subsection{Source projection and output queries}
The zero-extended source and occupancy are projected separately onto the fixed computational grid. If $r=N_{\mathrm{obs}}/M$ is an integer, the implementation uses disjoint block means,
\begin{equation}
(P\rho)_{ij}=\frac1{r^2}\sum_{p_1,p_2=0}^{r-1}\rho_{ri+p_1,rj+p_2},
\qquad
(P\chi)_{ij}=\frac1{r^2}\sum_{p_1,p_2=0}^{r-1}\chi_{ri+p_1,rj+p_2}.
\label{eq:app-source-projection}
\end{equation}
The projected source is not divided by occupancy. Geometry and occupancy are prepared in NumPy float64 and converted to float32 model tensors. During training and inference, normalized source values are scattered to the observation grid and block-averaged on the graphics processing unit (GPU) in float32. Coarser volume fields use the same averaging rule, while each boundary field is transferred directly from the markers. Block averaging preserves the zero-extended source integral under the corresponding cell areas, up to floating-point roundoff, while discarding variation within each block.

For grid centers $x_i=(i+1/2)/M$, the query operator uses linear weights between neighboring centers and the first or last pair for one-sided extrapolation in the outer half-cells. Tensor products give the two-dimensional rule. Thus queries near the box boundary can have signed extrapolation weights. The physical prediction is $\widehat u(y)=S[Q_{\mathcal Y}v_M](y)$. Increasing query density does not add computational-grid degrees of freedom. No PDE solve, residual correction or hard boundary overwrite occurs in prediction.

\subsection{Boundary-encoded Fourier control}
\label{sec:fnocontrol}
The BG-FNO control has the same marker-encoder architecture, transfer, source projection and query rules, with independently fitted weights. It replaces the multilevel response with a Fourier response on the fixed finest grid. Its input is
\[
[V_0,E_0,\mathcal U E_1,\mathcal U E_2]
\in\mathbb R^{B\times115\times32\times32},\qquad115=7+36+36+36.
\]
A pointwise $115\to24$ lift precedes four Fourier blocks. Each block adds a learned local $1\times1$ map to a spectral branch and applies a Gaussian error linear unit (GELU) activation. The spectral branch takes a two-dimensional fast Fourier transform (FFT) of real-valued features, maps the retained modes with learned complex weights, and transforms them back to the grid. The spectral map has independent complex $24\times24\times8\times8$ weights for the positive and negative first-coordinate frequency blocks of the two-dimensional real FFT. Four zero-padding cells are added at the upper end of each array axis before the Fourier blocks and removed afterward. The pointwise head is $24\to32\to1$, with GELU between its layers. Counting real and imaginary coordinates separately gives 597,305 trainable parameters, including the marker MLPs. The comparison uses this task-adapted Fourier architecture with the common training protocol, rather than the optimization settings of the original FNO study. The encoders have independently trained weights, and the two predictors have different parameter counts.

\section{Training, model selection and test evaluation}
This section records the original BGMO/BG-FNO fitting and paired evaluation. Appendix~\ref{app:ginosupplement} specifies the supplemental GINO execution on the same cohort.
\label{app:protocol}
\subsection{Data access and matched optimization}
\label{app:matchedretraining}
Both predictors use the same fixed $N=32$ training set: 1,024 geometries with eight fields each. Development uses 32 separate $N=32$ validation domains, eight from each same-family law. Calibration compares initial learning rates $3\times10^{-4}$ and $10^{-3}$ for four epochs per candidate with seed 2026102201. The selection metric is the equal-family mean relative $L^2$ error on the first four random validation fields; ties choose the earlier candidate. Both methods select $10^{-3}$. Final fits restart from the specified seeded initializations rather than continuing a calibration fit, and use 32 epochs, or 32,768 geometry-batch updates per fitted seed. Seeds are 2026102201 and 2026102202. Models are evaluated at the prescribed final epoch, rather than an epoch selected by test error or the best validation score.

A geometry and all eight of its fields define one update. The loss is
\begin{equation}
\mathcal L_{\mathrm{train}}=\frac18\sum_{k=1}^{8}
\frac{\|\widehat{\widetilde u}_k-\widetilde u_k^{\rm ref}\|_2^2}
{\max(\|\widetilde u_k^{\rm ref}\|_2^2,10^{-20})}.
\end{equation}
The adaptive moment estimation optimizer (Adam) uses $(\beta_1,\beta_2)=(0.9,0.999)$, $\epsilon=10^{-8}$ and zero weight decay. The gradient norm is clipped at 10 after all fields. For a fit of $T$ epochs, epoch $e=0,\ldots,T-1$ uses
\[
\eta_e=\eta_0\left[0.1+0.45\left(1+\cos\frac{\pi e}{T-1}\right)\right].
\]
This applies to both four-epoch calibration and 32-epoch final fits. Geometry order is the permutation generated by NumPy \texttt{default\_rng(SeedSequence([fit\_seed,e,485]))}. The same seed/order convention applies to both methods. Training uses float32 with TensorFloat-32 arithmetic disabled for matrix multiplication and convolution; Fourier parameters use complex64. The experiments use PyTorch 2.5.1, NumPy 1.26.4 and SciPy 1.13.1.

BGMO training uses 8,192 calibration and 65,536 final-fit updates. The BG-FNO checkpoints were trained with the same specified data, loss, calibration opportunities and final update budget. These matched choices do not equalize parameter counts or isolate one architectural component.

\subsection{Confirmation domains and evaluated models}
The same-family confirmation has 128 physical domains, 32 per family. Composition confirmation has 32, 16 per family. Each is paired at $N=32$ and $N=64$, for 320 geometry-resolution instances, each with four random mixed fields and two manufactured controls. Physical source and boundary parameters are identical within a resolution pair. Inputs and geometry/load identities were frozen before reference solves; evaluator and four checkpoint identities were frozen before model access to these cohorts. Every prescribed case is included. The test results are not used to select hyperparameters or checkpoints.

The confirmation root seed is 202610240501. Its split codes are 20 for same-family and 30 for composition; family codes are aligned 0, oblique 1, curved 2, perforated 3, three-hole 4 and curved-with-hole 5. For slot $j$ and generation attempt $a$, the geometry random-number generator uses \texttt{SeedSequence([root,split,family,j,a,101])}; random field $k$ uses the first generated integer of \texttt{SeedSequence([root,split,family,j,a,k,809])}. Geometry-validity and duplicate checks are applied before reference computation or prediction. No duplicate was found among the recorded geometry, shape, observed-mask and recoverable field identities; repeated axis-aligned occupancy masks are also excluded. This audit cannot assess analytic subcell boundaries absent from older records. After the confirmation inputs were fixed, reference or prediction failures could not lead to replacement, relaxed tolerances or error-based exclusion.

Each model is evaluated at the prescribed final checkpoint for each of the two optimization seeds.

\subsection{Metrics and conditional intervals}
For one physical field, reported relative error is
\begin{equation}
e=\left[
\frac{h_{\mathrm{obs}}^2\sum_i(\widehat u_i-u_i^{\rm ref})^2}
{\max(h_{\mathrm{obs}}^2\sum_i(u_i^{\rm ref})^2,10^{-30})}
\right]^{1/2},
\label{eq:app-current-metric}
\end{equation}
using every native active center, including adverse boundary locations. For each fitted seed, errors are averaged across the four random fields, then geometries within each family, then families equally. The two seed-specific scalar errors are averaged; predictions are not ensembled. Manufactured fields are excluded from the primary mean. All 1,280 model/seed/geometry evaluations completed, producing errors for 7,680 fields.

Ratios divide the two complete equal-family means after seed averaging; they are not means of field-wise or seed-wise ratios. Adverse geometry counts compare the seed-averaged four-field geometry means. Conditional 95\% percentile intervals use 2,000 physical-geometry resamples stratified by family, with base bootstrap seed 202610240503. Each draw carries the same geometry for both models and both fitted seeds; the ratio is recomputed for each draw. The comparison-specific integer seed adds to this base the value represented by the first eight hexadecimal digits of the 256-bit Secure Hash Algorithm (SHA-256) digest of \texttt{split:N:scope}. Here the split code is \texttt{T\_ID} for the training geometry families or \texttt{T\_comp} for the geometric compositions, and scope is \texttt{seed\_average} or the fitted-seed identifier. Resampling uses Python \texttt{random.Random} with replacement within the sorted family strata. These descriptive intervals condition on fitted checkpoints and exclude training-data, optimization-seed and calibration-selection uncertainty. They are not simultaneous significance guarantees.

\subsection{Original paired-evaluation intervals}
The original BGMO/BG-FNO estimates below predate the GINO supplement. Their geometry-resampling intervals condition on the two fitted models per method and are not simultaneous three-model comparisons. Replayed errors agree within floating-point tolerance.
\begin{table}[htbp]
\centering\small
\caption{Original paired-evaluation errors of the Boundary-to-Grid Multiscale Operator (BGMO) and a boundary-to-grid Fourier neural operator (BG-FNO) under a common training and model-selection protocol. Here $N$ is the observation and output-query resolution per coordinate; the finest computational grid remains fixed at $M=32$. Errors are mean relative $L^2$. Reduction is $100(1-E_{\mathrm{\method{}}}/E_{\text{BG-FNO}})$; its conditional interval is expressed in the same percentage units. Means average scalar errors from independently fitted seeds, not ensemble predictions. Adverse counts compare seed-averaged geometry errors. All primary cells and all prescribed domains are reported.}
\label{tab:originalpairintervals}
\begin{tabular}{@{}lrrrrrr@{}}
\toprule
Cohort & $N$ & \shortstack{\method{}\\error} & \shortstack{BG-FNO\\error} & \shortstack{Reduction\\(\%)} & \shortstack{Conditional 95\%\\interval (\%)} & \shortstack{\method{}\\worse}\\
\midrule
Same family & 32 & 0.020367 & 0.032675 & 37.67 & $[36.66,38.63]$ & 0/128\\
Same family & 64 & 0.038504 & 0.051541 & 25.29 & $[24.50,26.12]$ & 0/128\\
Composition & 32 & 0.027092 & 0.046109 & 41.24 & $[39.10,43.36]$ & 0/32\\
Composition & 64 & 0.039760 & 0.060523 & 34.31 & $[32.61,36.09]$ & 0/32\\
\bottomrule
\end{tabular}
\end{table}

\subsection{Individual-load exceptions and refinement}
The lower aggregate errors do not imply improvement for every random field. Table~\ref{tab:current-field-exceptions} counts fields for which BGMO has a larger relative error than BG-FNO, reported separately for each fitted seed. Every seed-averaged four-field geometry mean favors BGMO in this inventory, while these individual exceptions remain.
\begin{table}[htbp]
\centering\small
\caption{Random-field exceptions for the Boundary-to-Grid Multiscale Operator (BGMO) and a boundary-to-grid Fourier neural operator (BG-FNO): BGMO has higher relative error. Each denominator counts the four random fields on every domain for the specified optimization seed. Manufactured controls are excluded. Here $N$ is the observation and output-query resolution per coordinate.}
\label{tab:current-field-exceptions}
\begin{tabular}{@{}llrr@{}}
\toprule
Cohort & Resolution & Seed 2026102201 & Seed 2026102202\\
\midrule
Same family & 32 & 6/512 & 11/512\\
Same family & 64 & 8/512 & 2/512\\
Composition & 32 & 0/128 & 2/128\\
Composition & 64 & 0/128 & 1/128\\
\bottomrule
\end{tabular}
\end{table}

After averaging fitted-seed scalar errors, BGMO's fine/coarse mean-error ratios are 1.890542 on same-family and 1.467600 on composition domains. Every corresponding geometry mean worsens, 128/128 and 32/32. BG-FNO's ratios are 1.577388 and 1.312606, with 126/128 and 32/32 adverse geometry pairs. Thus BGMO's lower absolute errors coexist with a larger proportional increase when transferring from training at $N=32$ to unseen $N=64$ observations and queries without fine-tuning. This test changes observations, output queries and discrete references together while the computational grid remains fixed; it does not isolate one sampling mechanism or establish continuous PDE convergence.

\section{Original paired-evaluation inference procedure}
\label{app:matchedcosts}\label{app:matchedretrainingcost}
\subsection{Measurement procedure}
This section describes the original BGMO/BG-FNO timing procedure only. The common-cohort three-model costs in the main text use the supplemental procedure in Appendix~\ref{app:ginosupplement}. Original paired inference was timed after the accuracy evaluation. The fixed subset contains the first domain from each of the four same-family and two composition families at both resolutions, for both models and fitted seeds: 48 configurations. Each configuration uses three warmup calls and five timed calls, with six fields per call, giving 240 measured calls. Model weights remain resident on the RTX A6000. Learning and evaluation use two assigned host-processor cores and two threads for PyTorch and the linear-algebra library.

Each call recomputes learned geometry conditioning, source projection, boundary-value features, the network response, output interpolation and physical rescaling, and returns the predictions to host memory. The geometry is already prepared and the normalized loads are resident on the GPU. New-load normalization and host-to-device transfer, archive access, geometry preparation, checkpoint loading and process startup are excluded. Device synchronization immediately precedes and follows the timed interval. The measurements are wall times for this procedure, rather than isolated GPU kernel times or cold-start deployment times.

Means, medians and p10--p90 ranges pool the five repeats across the selected geometry and seed combinations in each reported group. The two seeds are separate single-model executions, not ensemble inference. The ranges describe the measured workload and are not confidence intervals. All observations, including the upper tail, are included. Outside the timing interval, warmup and timed outputs are compared with the corresponding accuracy-evaluation predictions, using the physical tolerance $3\times10^{-7}+10^{-5}|u|$.

\subsection{Memory and comparison scope}
GPU memory is the maximum allocated tensor memory within the corresponding prepared-case inference windows. It includes resident parameters, prepared geometry, normalized loads and transient tensors; it excludes reserved allocator pools, device context and driver memory. These values are not minimum whole-process memory requirements. Concurrent host activity and finite sampling intervals limit the interpretation of resource estimates.

The comparison concerns repeated inference on the stated prepared workloads. It does not quantify startup, preparation for a new geometry, or an extended stream of newly transferred loads. The models follow matched scientific training and selection protocols, but no controlled training-time benchmark was performed under identical execution conditions. Training wall time, total learning cost and energy are therefore not compared.

\clearpage
\section{Common-cohort frozen GINO supplement}
\label{app:ginosupplement}
The geometry-informed neural operator (GINO) supplement uses exactly the primary confirmation cohort: 128 same-family and 32 composition domains, paired at observation/output resolutions $N=32$ and $N=64$. These domains had already been evaluated by the Boundary-to-Grid Multiscale Operator (BGMO) and boundary-to-grid Fourier neural operator (BG-FNO). The supplement is not a new independent blind confirmation. All six final checkpoints were fixed before the supplemental calls, including the two previously trained GINO fits. No new training, model selection, data generation, label solve, case replacement or exclusion was performed. The supplement evaluates all prescribed domains and fields, including adverse cases.

All three methods share the fixed training index, physical scale, loss, optimizer and learning-rate schedule, validation cohort, two four-epoch calibration candidates and two 32-epoch final fits described in Appendix~\ref{app:protocol}. Each has zero weight decay. Final checkpoints are used; capacities are 117,241, 597,305 and 767,841 trainable real scalars for BGMO, BG-FNO and GINO. GINO uses the task-adapted graph/Fourier architecture specified in Appendix~\ref{app:baselineadaptations}; its graph transforms use physical quadrature weights, a fixed radius and a fixed latent grid. The complete predictor is nonlinear despite the linear graph-transform option. These choices do not reproduce every published GINO configuration or isolate the effect of one component.

The three models and two fitted seeds give 1,920 geometry/seed/model executions and 11,520 per-field errors; each instance contains four random fields and two manufactured controls. All required predictions complete without case exclusion. The reported primary mean averages the four random errors, domains within each family, families equally and scalar errors from the two seeds. No predictions are ensembled. Replayed BGMO/BG-FNO per-field errors agree with the original evaluation within floating-point tolerance; the stored spatial illustrations retain the original predictions of the same checkpoints. Manufactured controls and conditional intervals are separate from the three-model primary mean.

The training and validation resolution is $N=32$ only. Evaluation at the unseen $N=64$ resolution uses no fine-tuning: observations, output queries and the discrete references all change together, while each of these three computational grids remains fixed. After averaging random-field and fitted-seed scalar errors within a physical domain, every BGMO and GINO domain has larger error at $N=64$, across all 160 domains. BG-FNO has 126/128 same-family and 32/32 composition increases. BGMO's mean error increases proportionally more than either control. This does not identify resolution mismatch, observation sampling, query interpolation or reference discretization individually as the cause.

\begin{table}[htbp]
\centering\small
\caption{Common-cohort errors by geometry family. BGMO is the Boundary-to-Grid Multiscale Operator, BG-FNO the boundary-to-grid Fourier neural operator and GINO the geometry-informed neural operator adaptation. Entries average four random fields and two fitted seeds within each physical domain, then domains in the family. All models train at $N=32$; $N=64$ is unseen observation/query resolution without fine-tuning. The first four families follow training laws; the last two are test compositions.}
\label{tab:commonfamilyerrors}
\begin{tabular}{@{}llrrr@{}}
\toprule
Family & $N$ & BGMO & BG-FNO & GINO\\
\midrule
Corner cut & 32 & 0.018791 & 0.032584 & 0.093292\\
Corner cut & 64 & 0.048115 & 0.056796 & 0.126083\\
Oblique straight-sided & 32 & 0.024980 & 0.039233 & 0.071120\\
Oblique straight-sided & 64 & 0.040755 & 0.055989 & 0.091940\\
Elliptic & 32 & 0.015045 & 0.022385 & 0.040564\\
Elliptic & 64 & 0.027102 & 0.042345 & 0.073189\\
Perforated square & 32 & 0.022650 & 0.036497 & 0.093107\\
Perforated square & 64 & 0.038044 & 0.051032 & 0.118444\\
Three holes & 32 & 0.028389 & 0.046760 & 0.132636\\
Three holes & 64 & 0.042955 & 0.061190 & 0.157993\\
Curved with hole & 32 & 0.025794 & 0.045458 & 0.109808\\
Curved with hole & 64 & 0.036565 & 0.059855 & 0.130437\\
\bottomrule
\end{tabular}
\end{table}

\subsection{Inference measurement scope}
The supplement times the same first domain from each family, both observation resolutions and both fitted seeds, for every model: 72 configurations. Each configuration has three warmups and five timed six-field calls, for 360 timed calls. The same RTX A6000 graphics processing unit (GPU), host allocation and synchronization convention are used. Calls begin with prepared geometry and normalized GPU-resident loads; learned conditioning, network/query processing, physical rescaling and host output are inside the timer. Archive reads, geometry preparation, input normalization/transfer, checkpoint loading and startup are excluded. Outputs are checked against the corresponding accuracy-evaluation predictions.

Empirical timing quantiles pool the five repeats and selected geometry/seed combinations. They are not confidence intervals. Allocated tensor-memory peaks are reset before preparation and cover preparation, input transfer, warmup and timed calls, a wider window than the application timer. Resident model weights, prepared geometry and transient tensors are included; reserved pools, device context and driver memory are excluded. These are not whole-process deployment minima. No controlled training-speed, total deployment-cost or energy comparison is established. The full-case evaluation clocks include archive access and recording overhead and are not reported as pure deployment latency.

\begin{table}[htbp]
\centering\small
\caption{Common-cohort prepared six-field timing distributions. BGMO is the Boundary-to-Grid Multiscale Operator, BG-FNO the boundary-to-grid Fourier neural operator and GINO the geometry-informed neural operator adaptation. $N$ is observation/query resolution. Times are milliseconds; [p10,p90] denotes empirical 10th--90th percentiles, not confidence intervals. Memory peaks in the main table cover the wider prepared-case window.}
\label{tab:commoncostdetail}
\begin{tabular}{@{}llrrrr@{}}
\toprule
Model & Cohort & $N$ & Mean & Median & [p10,p90]\\
\midrule
BGMO & Same family & 32 & 9.207 & 9.222 & [9.191, 9.284]\\
BGMO & Same family & 64 & 8.896 & 9.260 & [8.302, 9.384]\\
BGMO & Composition & 32 & 9.272 & 9.199 & [9.176, 9.301]\\
BGMO & Composition & 64 & 9.497 & 9.269 & [9.227, 9.309]\\
BG-FNO & Same family & 32 & 8.719 & 8.718 & [8.666, 8.768]\\
BG-FNO & Same family & 64 & 8.225 & 7.925 & [7.849, 8.758]\\
BG-FNO & Composition & 32 & 8.738 & 8.702 & [8.645, 8.756]\\
BG-FNO & Composition & 64 & 8.670 & 8.793 & [7.949, 8.854]\\
GINO & Same family & 32 & 9.695 & 9.752 & [9.210, 10.043]\\
GINO & Same family & 64 & 15.301 & 15.813 & [12.563, 17.195]\\
GINO & Composition & 32 & 9.619 & 9.514 & [9.089, 9.998]\\
GINO & Composition & 64 & 14.638 & 14.584 & [12.857, 16.907]\\
\bottomrule
\end{tabular}
\end{table}

\clearpage
\section{Additional baseline adaptations and protocol}
\label{app:baselineadaptations}
This experiment evaluates the boundary-to-grid Fourier neural operator (BG-FNO), a geometry-informed neural operator (GINO) adaptation and a locally reconstructed transport control. It uses the same fixed training set, common 32-domain validation cohort and physical normalization $S$ as the primary experiment, but a distinct test cohort. Identically named split categories or local indices do not identify the same physical domains across the two experiments. No error or timing value is transferred between cohorts, and no combined ranking with the primary Boundary-to-Grid Multiscale Operator (BGMO) fits is reported.

\subsection{Inputs, selection and evaluation}
The baseline validation cohort has 32 domains, eight per training family. The test cohort has 128 same-family domains and 32 composition domains, each paired at $N=32$ and $N=64$. Each instance has four random fields and two manufactured controls, using the geometry and load laws in Appendix~\ref{app:data}. Here $N$ denotes observation and output-query resolution per coordinate. The references use the same boundary-distance-aware discrete operator as the primary experiment. Reference arrays for this cohort are distinct from those of the primary experiment. All prescribed cases are included; test errors did not determine the checkpoints, hyperparameters or adaptations.

Each model receives all supplied volume source samples and boundary positions, normals, arc weights and Dirichlet values through its own input representation. Neither a reference matrix nor a solution label is available to a predictor. All methods use $-f/S$, $g/S$ and prediction scale $S$, without validation/test normalization fitting. Access to the same physical observations does not make the encoded representations or their information loss identical.

The training set has 1,024 geometries with eight fields per geometry at $N=32$. Each calibration candidate trains for four epochs with initial learning rate $3\times10^{-4}$ or $10^{-3}$, using seed 2026102201. Selection uses equal-family mean relative $L^2$ error on the four random validation fields. All three adaptations select $10^{-3}$. Final models restart from their seeded initializations and train for 32 epochs, or 32,768 geometry-batch updates, for each of seeds 2026102201 and 2026102202. Data-order seeds, per-field relative squared loss, cosine learning-rate decay, optimizer moments and gradient clipping follow Appendix~\ref{app:matchedretraining}. BG-FNO and GINO use zero weight decay; the transport control uses $10^{-4}$. This regularization difference was specified before selection and is not removed by the common update budget. Capacities are not equalized. The final epoch is fixed, and test results are not used for continuation or selection.

The reported error applies Equation~\eqref{eq:app-current-metric} at every native active center. Scalar errors are averaged across the four random fields, domains within each family, families equally and the two fitted seeds. Predictions are not ensembled. Manufactured controls are excluded from this mean. The main table contains every same-family/composition and coarse/fine cell; the family plot includes all six geometry laws. No new confidence intervals are inferred for this study from the primary cohort's intervals. Earlier BGMO fits originally evaluated on this cohort used a different validation and calibration protocol and are excluded from this controlled baseline comparison; their results cannot be used to extend the current BGMO/BG-FNO ordering to these baselines.

\subsection{GINO task adaptation}
The implementation uses graph integral-transform and Fourier components from \texttt{neuraloperator} 2.0.0. Separate volume and boundary streams lift their input features to 32 channels. The volume stream receives the normalized source, coefficient channels, occupancy and position/spacing features; the boundary stream receives normalized Dirichlet values, positions, normals and boundary-type/coefficient channels. Linear graph integral transforms use physical radius $1/8$, with volume cell-area and boundary arc-length quadrature weights. They aggregate onto a fixed $32\times32$ latent Cartesian grid. That grid also receives occupancy, coefficient, coordinate and signed-distance features; the distance is computed from the observed union of active cells, not an unavailable reference stencil or analytic solution.

A four-layer, width-32 Fourier network retains 12 modes per coordinate. A graph integral transform from the latent grid to the requested queries and a $32\to128\to1$ pointwise head produce the solution. The scalar spacing feature uses the fixed latent-grid spacing; graph quadrature and neighbor sets still use native observations. The model has 767,841 trainable real scalars. Graph accumulation uses a vectorized index-add sum. This is a task-specific adaptation with independently trained weights, not an original-author checkpoint or an exhaustive search over GINO configurations. In particular, the radius, latent grid and widths remain fixed while observation and query density change.

\subsection{Transport-based Fourier control}
This locally reconstructed model is inspired by the optimal-transport neural operator of \citet{li2025otno}; its code is a local reconstruction rather than the authors' implementation. Separate balanced entropic transport problems map uniform active-volume measure and arc-weighted boundary measure to a shared uniform latent grid. If $n$ is the number of active observations, the latent side length is $\lfloor\sqrt{3n}\rfloor$. Thus its computational resolution changes with the domain and observation density, unlike the fixed grids of the other two controls.

Geometry preparation uses float64 arithmetic, entropic regularization $10^{-3}$ and a relative marginal $L^1$ tolerance of $10^{-3}$. The continuation regularizations are $0.1,0.03,0.01,0.003,0.001$, with respective maximum iteration counts $40,40,60,80,400$. Transport barycenters determine nearest-sample input reads, and output decoding uses nearest unsnapped volume barycenters. The feature tensor combines normalized volume and boundary values with geometry, coefficient and distance channels. A 19-channel input enters a width-24 Fourier network with four blocks and eight retained modes per coordinate. The predictor has 602,425 trainable real scalars and runs in float32.

Supplying every physical observation to preprocessing does not imply preserving each sample in the latent representation: nearest-sample reads and decoding can discard variation or duplicate outputs. The present experiment does not establish that this accounts for the observed errors. Its geometry-dependent latent size, nearest-sample transfer, finite optimization settings and separate weight decay limit conclusions to this implementation. The results must not be interpreted as reproducing, or establishing the performance of, the published optimal-transport method.

\subsection{Prepared inference measurements}
All timing comparisons within this study use the same NVIDIA RTX A6000 graphics processing unit (GPU), two assigned host cores and two PyTorch/linear-algebra threads. The selected subset uses local domain index zero in each of the four same-family and two composition families, both observation resolutions and both fitted seeds. Each configuration has three warmup calls followed by five synchronized timed calls, each predicting six fields. There are 8 geometry--seed configurations and 40 timed batches per model and resolution for same-family domains; composition has 4 configurations and 20 batches. Validation timings are not included in the main results.

The timer starts with prepared geometry and normalized GPU-resident loads. It includes learned conditioning, source/boundary feature computation, network evaluation, query decoding, physical rescaling and output transfer to host memory. It excludes archive access, input normalization and transfer, geometry or transport-map construction/loading, checkpoint loading and process startup. The transport measurements all reuse cached maps. Consequently, the latency comparison cannot establish new-geometry or cold-start costs. No missing preparation, training, startup or energy measure is estimated.

Table~\ref{tab:baselinecostdetail} reports pooled means, medians and empirical 10th--90th percentiles (p10--p90); these ranges are not confidence intervals. Peak memory is allocated GPU tensor memory, in mebibytes (MiB), after resetting the peak counter before geometry preparation for each selected configuration and through its warmup and timed calls. This window includes resident parameters, prepared representations, loads and transient tensors, and differs from the narrower application timer. Reserved allocator pools, device context and driver memory are excluded; the values are not minimum deployment requirements. The regularization groups are kept separate, and neither times nor memory are pooled with the primary experiment.

\begin{table}[htbp]
\centering\small
\caption{Measured prepared inference on the separate baseline cohort, six fields per batch. BG-FNO is the boundary-to-grid Fourier neural operator. $N$ is observation/query resolution. Timing units are milliseconds, and peak memory is allocated tensor memory in mebibytes (MiB). Means and medians include all measured samples; [p10,p90] is the empirical 10th--90th percentile range, not an uncertainty interval. Transport-control regularization differs from BG-FNO/GINO. Cold geometry/transport construction and startup are excluded from latency.}
\label{tab:baselinecostdetail}
\begin{tabular}{@{}llrrrr@{}}
\toprule
Model & Cohort/$N$ & Mean & Median & [p10,p90] & Peak MiB\\
\midrule
BG-FNO & Same family/32 & 10.519 & 10.583 & [10.301, 10.766] & 20.34\\
BG-FNO & Same family/64 & 10.473 & 10.593 & [9.632, 10.793] & 20.65\\
BG-FNO & Composition/32 & 10.089 & 10.415 & [9.356, 10.539] & 20.36\\
BG-FNO & Composition/64 & 10.602 & 10.502 & [10.451, 10.831] & 20.68\\
\midrule
\multicolumn{6}{@{}l}{Separate regularization: weight decay $10^{-4}$}\\
Transport control & Same family/32 & 6.071 & 6.086 & [5.895, 6.257] & 25.15\\
Transport control & Same family/64 & 6.065 & 6.084 & [5.663, 6.309] & 72.03\\
Transport control & Composition/32 & 5.884 & 5.919 & [5.595, 6.121] & 25.15\\
Transport control & Composition/64 & 6.363 & 6.284 & [6.178, 6.439] & 72.03\\
\bottomrule
\end{tabular}
\end{table}

\clearpage
\section{Transport control on a separate cohort}
\label{app:olderbaselines}
The local transport-based Fourier control in Appendix~\ref{app:baselineadaptations} was evaluated on a different test cohort from the common-cohort GINO supplement. Its comparison with the boundary-to-grid Fourier neural operator (BG-FNO) uses the same observed test domains within this appendix, but the transport control has Adam weight decay $10^{-4}$ rather than zero. Thus these are contextual task-adaptation results, not an identical-optimizer ranking. The code is locally reconstructed and must not be interpreted as an official optimal-transport neural operator reproduction. No transport result is available on the primary cohort and none is inferred through a common BG-FNO comparator.
\begin{table}[htbp]
\centering\small
\caption{Mean relative solution errors on the separate transport-control cohort. BG-FNO is the boundary-to-grid Fourier neural operator. Each cell averages four random fields, equally weighted geometry families and scalar errors from two fitted seeds; $N$ is observation/query resolution. The transport control has different regularization. These cells must not be pooled with the primary common-cohort comparison.}
\begin{tabular}{@{}lrrrr@{}}
\toprule
 & \multicolumn{2}{c}{Same family} & \multicolumn{2}{c}{Composition}\\
Model & $N=32$ & $N=64$ & $N=32$ & $N=64$\\
\midrule
BG-FNO & 0.03222 & 0.05116 & 0.04374 & 0.05931\\
\midrule
Transport, distinct regularization & 0.21467 & 0.16701 & 0.29494 & 0.27308\\
\bottomrule
\end{tabular}
\end{table}
The transport control's latent size changes with the number of active observations. Its errors decrease under denser evaluation on this cohort, but remain substantially larger than the BG-FNO values shown here. That trend is not an isolated resolution-transfer test of fixed computation or evidence of continuous-solution convergence. Cached-map prepared timings in Appendix~\ref{app:baselineadaptations} exclude construction of transport maps and do not establish cold-start or total-cost superiority.

\clearpage
\section{Selected-field solution errors and finite-difference residuals}
\label{app:spatialdiagnostics}\label{app:spatial}
This appendix examines the discrete-equation residuals of the predictions illustrated in Section~\ref{sec:carrier}. The models are the Boundary-to-Grid Multiscale Operator (BGMO) and the boundary-to-grid Fourier neural operator (BG-FNO). The displayed cases use optimization seed 2026102201 and random field 0. They are local index zero from the three-hole and curved-with-hole composition families and the perforated same-family group, paired across observation/query resolutions $N=32$ and $N=64$. The case/field rule is fixed before export without ranking errors, and all six resolution instances are retained. These illustrations are individual predictions, rather than another independent test or a representative statistical sample.

\begin{figure}[htbp]
\centering
\includegraphics[width=\linewidth]{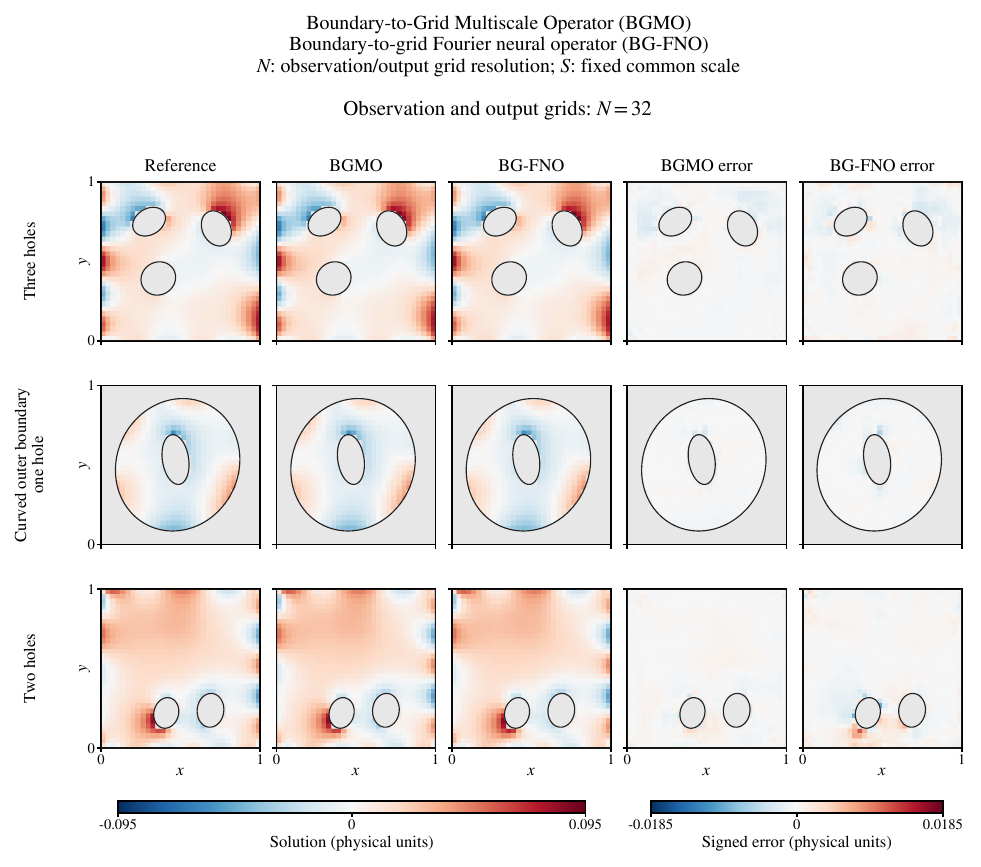}
\caption{Predictions and signed errors relative to the discrete reference at $N_{\mathrm{obs}}=N_{\mathrm{out}}=32$, with fixed computation $M=32$. Rows show the fixed three-hole, curved-with-hole and two-hole domains. Both models use the same physical loads and references. Solution and error scales are shared with Figure~\ref{fig:currenterror64}; exterior regions and holes are masked by the analytic geometry.}
\label{fig:currenterror32}
\end{figure}

Let $u_N^{\rm ref}$ be the discrete reference and $\widehat u_N$ the physical prediction at the same active centers. The signed solution error is $e_N=\widehat u_N-u_N^{\rm ref}$, and its relative norm is $\|e_N\|_2/\|u_N^{\rm ref}\|_2$ for these nonzero reference fields. Figure~\ref{fig:currenterror64} shows the fine-resolution reference, predictions and errors in the main text; Figure~\ref{fig:currenterror32} gives the paired training-resolution maps here with the same physical color scales.

\subsection{Training-resolution prediction maps}

\subsection{Residual definition and normalization}

We evaluate each prediction in the same discrete system used to construct its reference,
$A_Nu_N^{\rm ref}=b_N$. The matrix $A_N$ represents the boundary-distance-aware finite-difference approximation to $-h_{\mathrm{obs}}^2\Delta$, where $h_{\mathrm{obs}}=1/N_{\mathrm{obs}}$; the right-hand side $b_N$ includes $-h_{\mathrm{obs}}^2f$ and the prescribed Dirichlet contributions (Equation~\eqref{eq:reference}). For a physical prediction, define
\begin{equation}
\mathfrak r_N=A_N\widehat u_N-b_N,
\qquad D_N=\operatorname{diag}(A_N),
\qquad \delta_N=D_N^{-1}\mathfrak r_N.
\label{eq:currentresidual}
\end{equation}
The vector $\mathfrak r_N$ is the residual of the original discrete equations. Up to the small reference-solve residual, $\mathfrak r_N\approx A_Ne_N$: solution error compares values directly, whereas the residual also depends on their finite-difference combinations. Neither training objective contains a residual term. Table~\ref{tab:currentspatialmetrics} reports its relative norm $\|\mathfrak r_N\|_2/\|b_N\|_2$; it does not report a norm of $\delta_N$. The implemented relative norm uses $\max(\|b_N\|_2,10^{-30})$ in the denominator; every displayed field has nonzero $\|b_N\|_2$.

\begin{figure}[htbp]
\centering
\includegraphics[width=\linewidth]{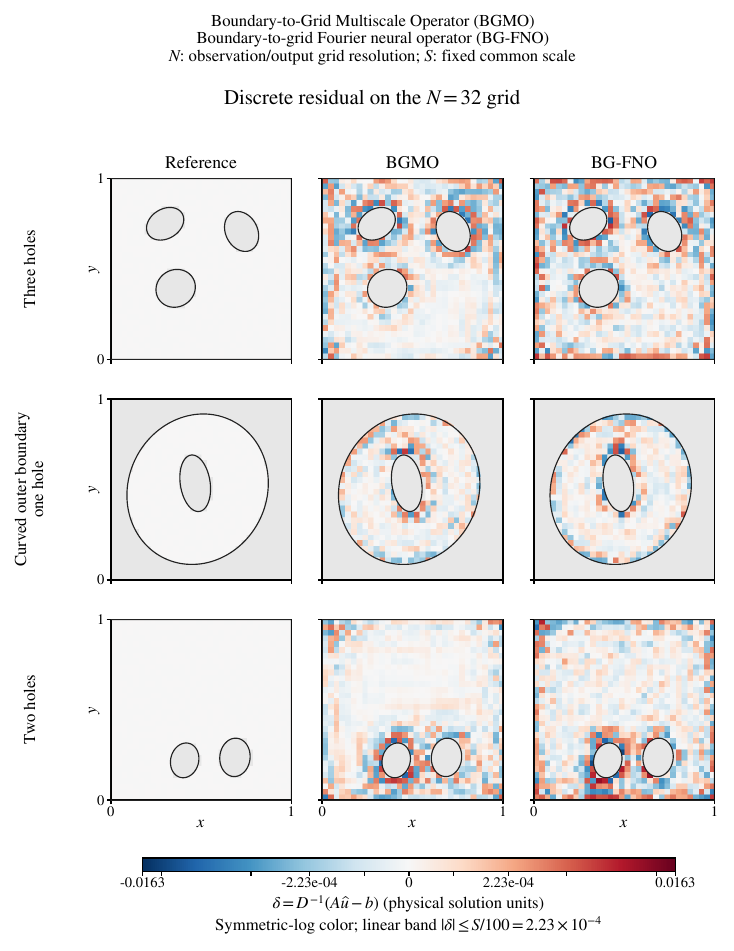}
\caption{Signed diagonal-scaled finite-difference residuals $\delta_N$ at $N=32$, in physical solution units. Columns show the stored reference, BGMO and BG-FNO on the same fixed domains and loads as Figure~\ref{fig:currenterror32}. All panels and Figure~\ref{fig:currentresidual64} share a symmetric-log color scale, with a linear interval $|\delta_N|\leq S/100$. These maps use diagonal scaling; Table~\ref{tab:currentspatialmetrics} reports relative norms of the unscaled residual $\mathfrak r_N$.}
\label{fig:currentresidual32}
\end{figure}

\begin{figure}[htbp]
\centering
\includegraphics[width=\linewidth]{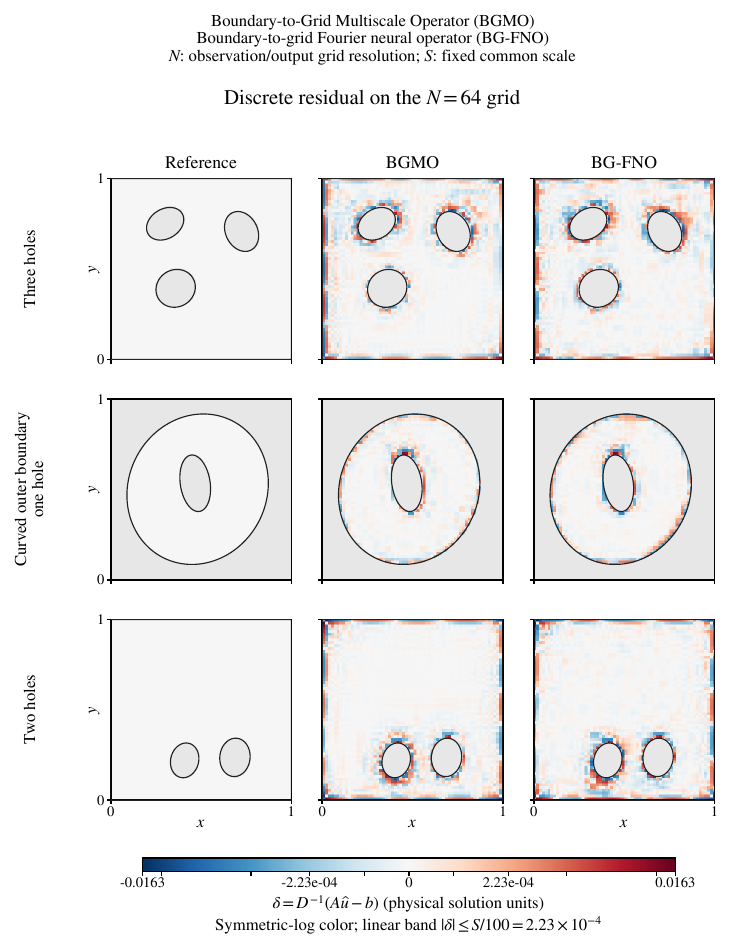}
\caption{Signed diagonal-scaled residuals for the same physical examples at $N=64$, with the shared scale of Figure~\ref{fig:currentresidual32}. The fine-grid reference system is applied to predictions queried from the fixed computational grid. The residuals are evaluated after prediction and are not used to correct the predicted fields.}
\label{fig:currentresidual64}
\end{figure}

The residual maps instead display the signed entries of $\delta_N$, in physical solution units. Finite-difference coefficients can become large near cut boundaries because the distances from a center to the boundary vary. Dividing by the local diagonal coefficient reduces the influence of this row-coefficient variation on the color scale. This rescaling is used for visualization and does not alter either prediction. Figures~\ref{fig:currentresidual32} and~\ref{fig:currentresidual64} use the same symmetric-log scale across cases, resolutions and models, with a linear interval $|\delta_N|\leq S/100$ and logarithmic scaling outside it. No extreme values are clipped. The reference column checks the residual calculation; the stored references are also checked with an independently implemented difference action. No PDE solve or residual correction is applied to the neural predictions.

\begin{table}[htbp]
\centering\small
\caption{Solution errors and discrete residuals for the Boundary-to-Grid Multiscale Operator (BGMO) and a boundary-to-grid Fourier neural operator (BG-FNO) on the fixed examples. Here $N$ is the observation and output-query resolution per coordinate. Errors and residuals are per selected field, not cohort means. The relative discrete residual is $\|A\widehat u-b\|_2/\|b\|_2$ on the original row-scaled finite-difference system; it is not the diagonal-scaled residual used for visualization. Cases were fixed by geometry category and identifier before extraction, without ranking their errors.}
\label{tab:currentspatialmetrics}
\begin{tabular}{@{}lrrrrr@{}}
\toprule
& & \multicolumn{2}{c}{Relative solution error} & \multicolumn{2}{c}{Relative discrete residual}\\
\cmidrule(lr){3-4}\cmidrule(l){5-6}
Domain & $N$ & \method{} & BG-FNO & \method{} & BG-FNO\\
\midrule
Three holes & 32 & 0.02896 & 0.03386 & 0.05861 & 0.13037\\
Three holes & 64 & 0.03637 & 0.04744 & 0.05574 & 0.06894\\
Curved with hole & 32 & 0.02486 & 0.04057 & 0.02665 & 0.05017\\
Curved with hole & 64 & 0.03361 & 0.04802 & 0.10088 & 0.11783\\
Two holes & 32 & 0.02345 & 0.05442 & 0.05767 & 0.23008\\
Two holes & 64 & 0.04343 & 0.06036 & 0.05147 & 0.01541\\
\bottomrule
\end{tabular}
\end{table}

\FloatBarrier
\subsection{Observed errors and residuals}
BGMO has lower relative solution error than BG-FNO on all six displayed fields, while both models' errors increase at the finer resolution (Table~\ref{tab:currentspatialmetrics}). BGMO also has a smaller relative residual on the displayed cases except for the fine two-hole example: there, its solution error is lower but its relative residual is larger. Neither network attains the residual level of the stored discrete reference. The ordering of solution errors therefore need not agree with the ordering of residuals. Solution error compares predicted values with the reference values directly; the residual depends on their finite-difference combinations and the prescribed source and boundary terms.

These comparisons concern discrete reference solutions and their finite-difference equations. Refinement changes observations, output locations and the reference system together, so the observed trends do not isolate one sampling effect. The error and residual measurements do not establish convergence to the continuous Poisson solution or accurate Dirichlet traces, gradients or fluxes.

\subsection{Display conventions and array checks}
The main-text solution maps share limits $\pm0.095007655$ and signed-error maps $\pm0.018493885$ across both resolutions, all cases and models. Residual maps share limits $\pm0.016297835257712084$, base 10, linear threshold $S/100$ and linear scale 1. Extremes are not clipped. Exterior regions and holes are masked using the analytic geometry. Relative solution errors recomputed from the saved prediction arrays agree with the corresponding evaluation results. Stored reference residuals are checked by sparse matrix application and an independent difference action, without another PDE solve.

\clearpage
\section{Additional comparisons on complex geometries}
\label{app:gallery}
These additional examples were selected after evaluating the confirmation set. For optimization seed 2026102201 and random field 0, we show the domains with the minimum and maximum BGMO relative $L^2$ errors at $N=64$ in each of the perforated, three-hole and curved-with-hole families. Each domain is shown at $N=32$ and $N=64$ using the same physical source and boundary data. These extrema concern one fitted model and field index, rather than typical family performance. Different domains have different sampled loads, so the comparison does not isolate the effect of geometry. The main-text examples retain their fixed-index selection.

We also show the field with the largest BGMO-to-BG-FNO relative-error ratio across these three families, four random fields and both resolutions for this fitted seed. This is perforated domain 17 at $N=32$, field 3. Its $N=64$ counterpart is included although the error ordering reverses. Ties are resolved by geometry identifier, then field and resolution. The resulting seven domains and fourteen resolution instances were selected before their prediction arrays were extracted; no selected case was replaced and neither predictor was updated.

All four figures use one common physical solution scale and one common signed-error scale across this gallery, without clipping. The scales can differ from those in the main-text examples. Colors show physical solution values and signed prediction-minus-reference errors. The annotation $e_2$ is the per-field relative $L^2$ error in Equation~\eqref{eq:app-current-metric}, distinct from the physical error colors. Because loads differ, color intensity also depends on amplitude. Analytic outer boundaries and holes are overlaid, and exterior regions are masked. Computation remains fixed at $M=32$; paired $N=32$/$N=64$ evaluations change observations, queries and discrete references together. These selected examples illustrate individual predictions and exceptions, rather than another independent test or an estimate of their frequency.

\begin{figure}[p]
\centering
\includegraphics[width=\linewidth]{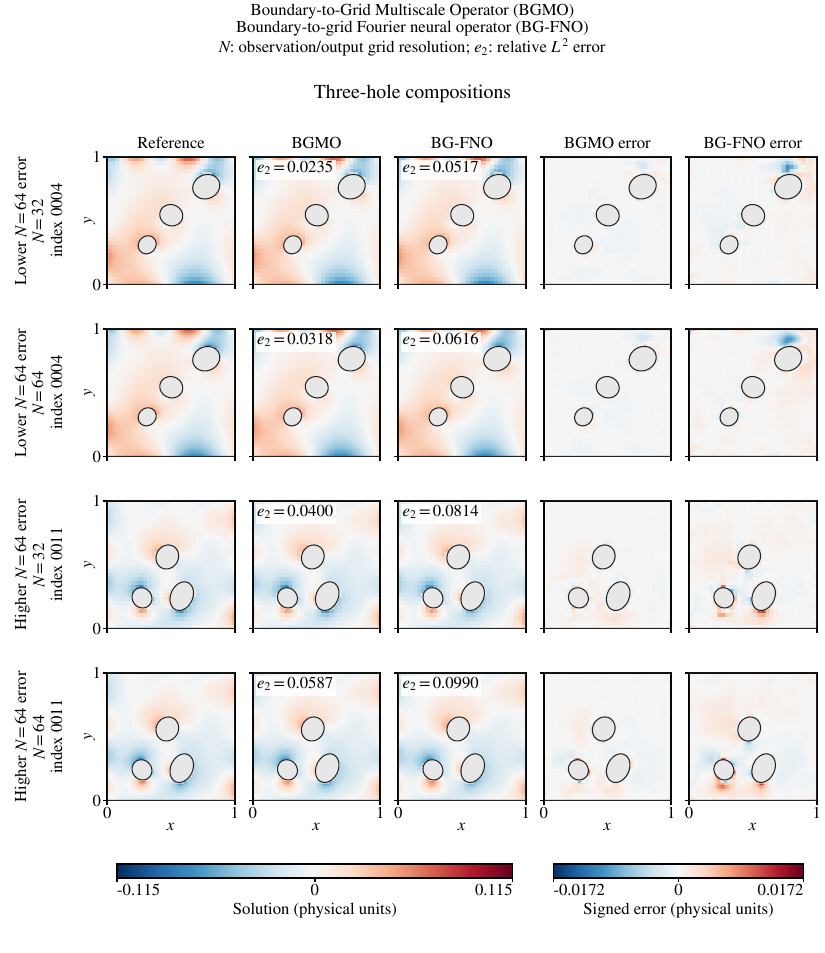}
\caption{Three-hole composition comparisons selected by error at $N=64$. Row pairs show the lower and higher BGMO-error cases selected at $N=64$ for field 0 and the stated optimization seed (local indices 4 and 11). Within each pair, the same physical domain and load are evaluated at $N=32$ and $N=64$ with fixed computation. Columns give the reference, BGMO and BG-FNO predictions, and signed prediction-minus-reference errors, using the gallery-wide physical scales and analytic hole masks. These selected extrema concern one field and fitted seed; they do not establish typical performance or arbitrary-topology robustness.}
\label{fig:gallery-three-holes}
\end{figure}

\begin{figure}[p]
\centering
\includegraphics[width=\linewidth]{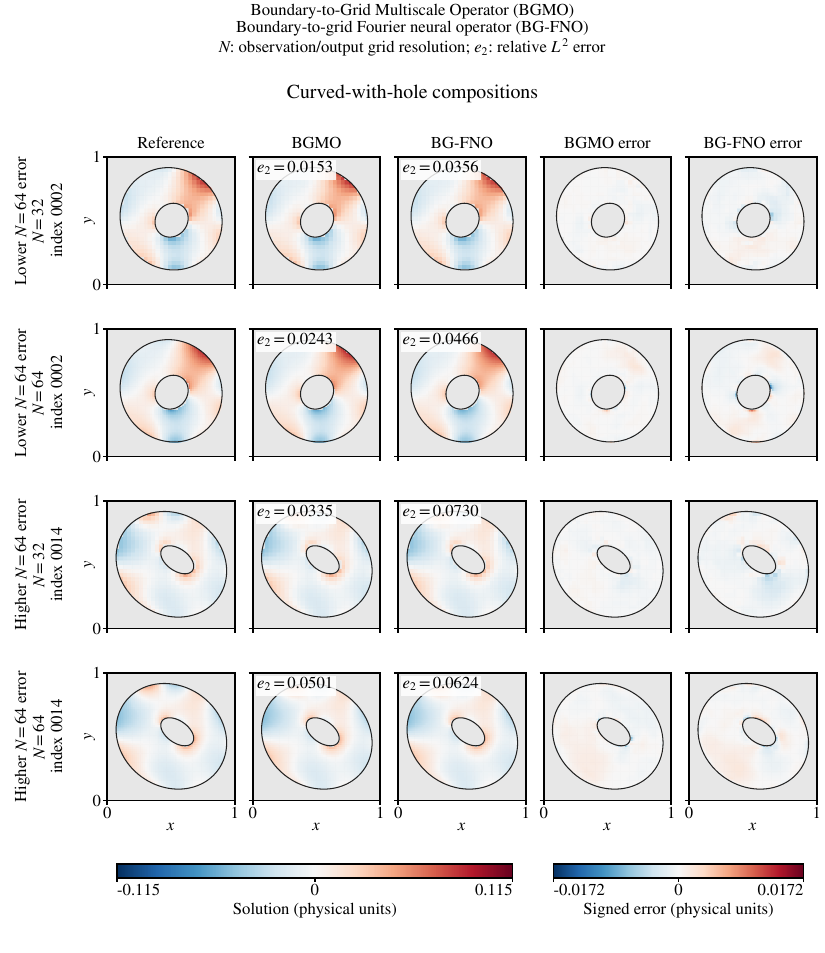}
\caption{Curved-with-hole composition comparisons selected by error at $N=64$. The lower and higher BGMO-error cases selected at $N=64$ for field 0 are shown in separate row pairs (local indices 2 and 14). $N=32$/$N=64$ rows share physical geometry and load, with fixed computation. Reference, BGMO and BG-FNO solutions are followed by signed solution errors on the same physical scales used throughout this gallery. Analytic outer and hole boundaries are overlaid and excluded regions are masked. Selection is post hoc and conditions on the stated model, field and resolution.}
\label{fig:gallery-curved-hole}
\end{figure}

\begin{figure}[p]
\centering
\includegraphics[width=\linewidth]{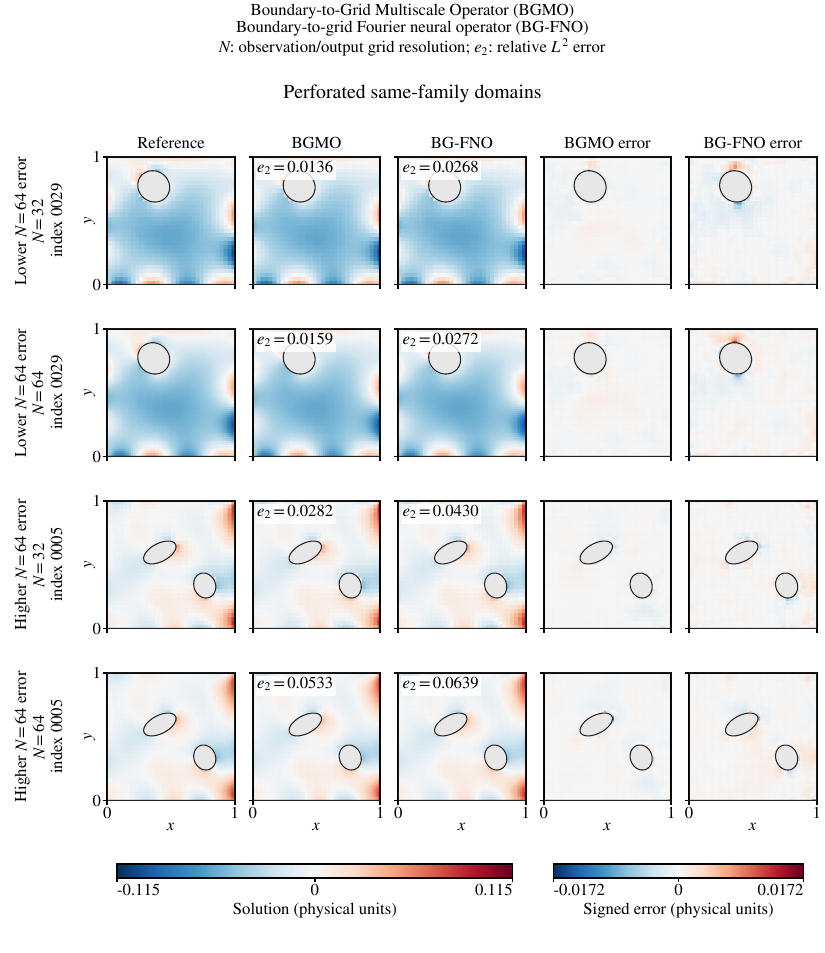}
\caption{Perforated-domain comparisons selected by error at $N=64$. The first row pair shows the case with lower error at $N=64$ (local index 29); the second shows the case with higher error at $N=64$ (local index 5), selected from this family's BGMO field-0 results. Each pair contains $N=32$ and $N=64$ observations and outputs for the same physical domain and load, with fixed computation. Columns show the discrete reference, both predictions and their signed solution errors. Scales are shared across this appendix gallery; holes and exterior regions are masked. These selected cases do not characterize every field or perforated geometry.}
\label{fig:gallery-holes}
\end{figure}

\begin{figure}[p]
\centering
\includegraphics[width=\linewidth]{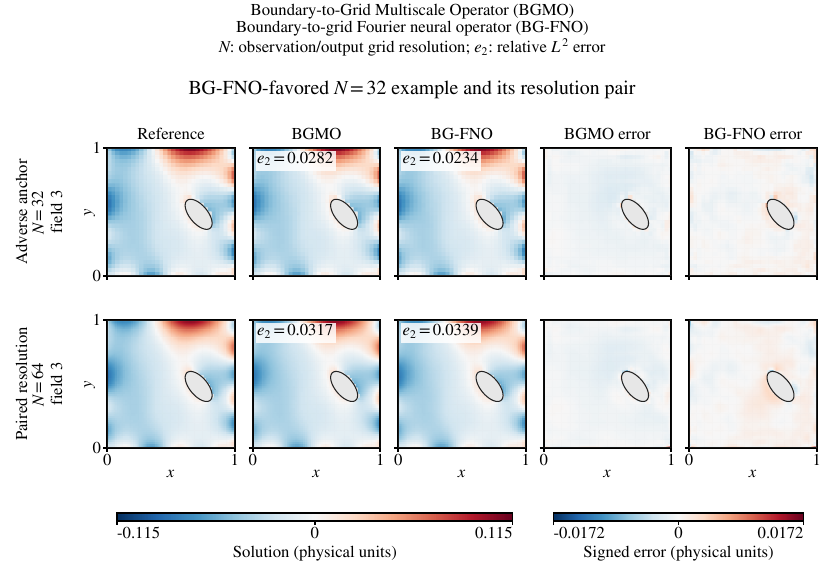}
\caption{A field from the three stated geometry families on which BG-FNO has lower $N=32$ error. This perforated domain (local index 17), random field 3 and the stated optimization seed give the largest BGMO/BG-FNO relative-error ratio among the specified complex families, random fields and both resolutions. Selection is based on the $N=32$ result; the $N=64$ row shows the same physical domain and load and is retained although its relative-error ordering reverses. Columns show the reference, both predictions and signed solution errors, with fixed computation and common gallery scales. This post hoc example illustrates an individual-field exception and does not estimate its frequency.}
\label{fig:gallery-adverse}
\end{figure}
\clearpage

\end{document}